\documentclass[american,aps,pra,reprint,superscriptaddress,longbibliography,floatfix,appendix]{revtex4-2}
\usepackage{comment}
\usepackage[T1]{fontenc}
\usepackage{inputenc}
\usepackage{color}
\usepackage{babel}
\usepackage{physics}
\usepackage{mathtools}
\usepackage{bbding}
\usepackage{pifont}
\usepackage{textcomp}
\usepackage{wasysym}
\usepackage{amsthm}
\usepackage{nicefrac}
\usepackage{wasysym}
\usepackage{dsfont}
\usepackage{amsmath}
\usepackage{bbm}
\usepackage{amssymb}
\usepackage{bbold}
\usepackage{graphicx}
\usepackage{enumitem}
\usepackage{calligra}
\definecolor{darkblue}{rgb}{0.0, 0.0, 0.55}
\usepackage{mathrsfs}

\usepackage[colorlinks=true,
allcolors=blue]{hyperref}

\hypersetup{
	colorlinks   = true,
	linkcolor    = blue,
	citecolor    = blue,
	urlcolor     = blue,
}

\usepackage{appendix}
\renewcommand{\selectlanguage}[1]{}
\makeatletter

\@ifundefined{textcolor}{}
{%
	\definecolor{BLACK}{gray}{0}
	\definecolor{WHITE}{gray}{1}
	\definecolor{RED}{rgb}{1,0,0}
	\definecolor{GREEN}{rgb}{0,1,0}
	\definecolor{BLUE}{rgb}{0,0,1}
	\definecolor{CYAN}{cmyk}{1,0,0,0}
	\definecolor{MAGENTA}{cmyk}{0,1,0,0}
	\definecolor{YELLOW}{cmyk}{0,0,1,0}
}

\usepackage{babel}
\usepackage{txfonts}
\usepackage{colortbl}\definecolor{myurlcolor}{rgb}{0,0,0.7}
\newcommand{\id}{{\operatorname{id}}}

\usepackage[normalem]{ulem}
\usepackage{graphicx}
\usepackage{tikz}
\usetikzlibrary{arrows.meta,calc,decorations.pathreplacing}
\usetikzlibrary{circuits.ee.IEC}

\newcommand{\Q}{\mathcal{Q}}

\newtheorem{theorem}{Theorem}

\newtheorem{lemma}{Lemma}

\newtheorem{proposition}{Proposition}
\newtheorem{definition}{Definition}
\newtheorem*{theorem*}{Theorem}
\newtheorem*{proposition*}{Proposition}
\newtheorem*{lemma*}{Lemma}

\def\tr{\operatorname{tr}}
\def\supp{\operatorname{supp}}
\def\St{\operatorname{St}}
\def\Ch{\operatorname{Ch}}

\def\id{\operatorname{id}}

\def\Sc{\operatorname{SC}}

\newcommand{\n}{\mathcal{N}}
\newcommand{\m}{\mathcal{M}}
\newcommand{\U}{\mathcal{U}}

\newcommand{\mc}[1]{\mathcal{#1}}
\usepackage{tikz}

\makeatletter
\newsavebox\myboxA
\newsavebox\myboxB
\newlength\mylenA
\newcommand*\xoverline[2][0.75]{
	\sbox{\myboxA}{$\m@th#2$}
	\setbox\myboxB\null
	\ht\myboxB=\ht\myboxA
	\dp\myboxB=\dp\myboxA
	\wd\myboxB=#1\wd\myboxA
	\sbox\myboxB{$\m@th\overline{\copy\myboxB}$}
	\setlength\mylenA{\the\wd\myboxA}
	\addtolength\mylenA{-\the\wd\myboxB}
	\ifdim\wd\myboxB<\wd\myboxA
	\rlap{\hskip 0.5\mylenA\usebox\myboxB}{\usebox\myboxA}
	\else
	\hskip -0.5\mylenA\rlap{\usebox\myboxA}{\hskip 0.5\mylenA\usebox\myboxB}
	\fi}
\makeatother
\usepackage{hyperref}
\begin{document}
\title{Coherence processing ability of a channel contributes to its thermodynamic utility}

\author{Dhanuja G.S.}\email{dhanujageet@gmail.com}
\affiliation{q4i, Centre for Quantum Science and Technology, International Institute of Information Technology, Hyderabad, Gachibowli, Telangana 500032, India}
\affiliation{Center for Computational Natural Sciences and Bioinformatics, International Institute of Information Technology, Hyderabad, Gachibowli, Telangana 500032, India}

\author{Himanshu Badhani}\email{himanshubadhani@gmail.com}
\affiliation{q4i, Centre for Quantum Science and Technology, International Institute of Information Technology, Hyderabad, Gachibowli, Telangana 500032, India}

\begin{abstract}
When the output of a quantum channel is brought to thermal equilibrium at temperature $T$, work can be extracted from the output state and from its correlations with a reference system. Maximizing this work over all inputs gives the free energy of the channel. It measures how distinguishable the channel is from one that sends every input to the thermal state. In this work, we ask how much free energy is lost by pinching a channel, that is, by measuring its input and output energies and discarding the outcomes. We bound this loss in terms of the channel's ability to detect, generate, or preserve coherence between distinct energy levels. For a channel that respects free time evolution, the loss is at most $k_{\mathrm{B}}T$ times the relative entropy between the original channel and its pinched counterpart. When the input and output Hamiltonians are nondegenerate, classical transition probabilities determine the remaining free energy. We show that pinched channels can be interconverted reversibly in the limit of many uses, even with energy degeneracies. Under transformations that preserve the thermalizing channel and use controls that respect free time evolution, the optimal net work per conversion equals the decrease in channel free energy. 
\end{abstract}

\maketitle

\section{Introduction}
The goal of quantum thermodynamics is to leverage quantum properties of a system to accomplish thermodynamic tasks like work extraction, erasure, and state and process conversion~\cite{SZA+03,RAR+11,GD15,CPB+17,WT26,JGW26,BGD26,BD26}. For quantum states, coherence in the energy eigenbasis provides advantage in such tasks~\cite{MSB+16,Gou22} over an incoherent state with identical energy population distribution. Indeed, the free energy $F^\beta(\rho)$ of a quantum state $\rho$ decomposes as $F^\beta(\rho)=F^\beta(\bar{\rho})+\beta^{-1}C(\rho)$~\cite{Jan06,LJR15,SCL+19,Gou22}, where $\bar{\rho}$ is the incoherent state in the Hamiltonian basis (called the quasi-classical states) achieved by pinching in Hamiltonian basis, and $C(\rho)=D(\rho\|\bar{\rho})$ is the measure of coherence in the energy eigenbasis~\cite{LJR15}. In this work, we ask how much of a quantum channel’s free energy is lost when its input and output energies are measured and the outcomes discarded. We derive bounds on this loss that depend on the channel’s coherence-processing ability, that is, its ability to detect, generate, or preserve coherence between distinct energy eigenspaces. When both Hamiltonians are nondegenerate, the free energy that remains is determined by the classical transition probabilities between energy eigenstates.

Extension of the theory of state thermodynamics to quantum processes has seen a great deal of interest in recent years~\cite{NG15,FBB19,BGC+26,BGD26,BGD26a,BD26,MSZ26}. With the possibility of programmable quantum circuits in near future~\cite{ZA25,TMV+18,TMM+25}, thermodynamically efficient manipulation of quantum channels becomes an important aspect of energy bounded quantum computation. Quantum resource theories provide a framework where we can systematically study the convertibility of quantum objects into one another under some \textit{free} set of operations~\cite{PV07,GHR+16,SAP17,BDW+19,LW19,LY20,LBL20}. In this work, we will focus our attention on the dynamical resource theoretic framework developed in~\cite{BGD26,BGD26a,BD26} to study the thermodynamics of quantum channels. In this framework, the free energy of a channel $\n_{A'\to A}$~\cite{SPSD25}, given by $F^\beta[\n]=\beta^{-1}D[\n\|\mc{T}^\beta]$ measures its thermodynamic resource. Here, $D[\cdot \|\cdot ]$ is the channel relative entropy and the absolutely thermal channel $\mc{T}^\beta(\rho)=\tr(\rho)\gamma^\beta$ is the unique free object of the resource theory. Therefore, $F^\beta[\n]$ measures the channel athermality. Operationally, $F^\beta[\n]$ is the maximum extractable work from the output of the channel and its correlations with a reference, that is, work extractable from the partial thermalization process $\n_{A'\to A}(\rho_{RA'})\to \rho_R\otimes \gamma^\beta_A$. In the asymptotic limit of many i.i.d. uses of $\n$, its free energy dictates the maximum yield of distillation of any unitary process from $\n$ under $\mc{T}^\beta$-preserving or Gibbs-preserving superchannels. Furthermore, owing to the asymptotic reversibility of this theory, the free energy difference $F^\beta[\n]-F^\beta[\m]$ measures the maximum work that can be extracted as the channel $\n_{A'\to A}$ transforms  to $\m_{B'\to B}$. Identifying the quantum resources that contribute to channel athermality becomes an intriguing research direction due to the crucial role the athermality plays in measuring the thermodynamic utility of a channel.

Our result extends the role of coherence in state athermality to quantum channels. We show that a channel's ability to detect or preserve coherence between distinct input energy eigenspaces and generate coherence between distinct output energy eigenspaces contributes to the channel athermality. When the input and output Hamiltonians are nondegenerate, our study of coherence processing ability of the channel becomes equivalent to the \textit{dynamical coherence} studied in~\cite{SCG20}. Another contribution to channel athermality comes from the athermality of the \textit{pinched channel}, obtained by applying energy pinching at both the input and the output. For nondegenerate Hamiltonians, this channel is fully described by transition probabilities between input and output energy eigenstates. We develop a resource theory of athermality for pinched channels and show that it is asymptotically reversible under free superchannels that admit realization by time-covariant pre and postprocessing.
\subsection{Outline}
The paper is structured as follows. The notations, definitions and facts required in proving the results and conventions surrounding them are discussed in Section~\ref{sec:prelim}. A review of resource theory of athermality with a brief introduction to the resource theory formalism is given in Section~\ref{sec:rt_framework}. The resource theory of state athermality and dynamical resource theory of athermality are reviewed in detail in this section. The main results of this work are in Sections~\ref{sec:gibbs-embed} and~\ref{sec:resource_theory}. In Section~\ref{sec:gibbs-embed}, we define coherence processing ability of a channel and its optimized form. We prove that the coherence processing ability is monotonically non-increasing under time-covariant superchannels. We provide upper bounds to the free energy of a channel in terms of its coherence processing ability and the free energy functions of its corresponding pinched channel. In Section~\ref{sec:resource_theory} , the dynamical resource theory of athermality under the Gibbs-preserving time-covariant superchannels is discussed where we prove the asymptotic reversibility of the resource theory for pinched channels. Finally, we conclude in Section~\ref{sec:concl}. The detailed proofs of some of the results are discussed in the appendix.
\section{Preliminaries}\label{sec:prelim}

The quantum state of a physical system in a Hilbert space $A$ is denoted by $\rho_A$ and the corresponding Hamiltonian of the system is represented by $H_A$. In a separable Hilbert space with tensor product structure $R \otimes A$, a bipartite quantum state is represented by $\rho_{RA}$ and its reduced states by $\tr_R(\rho_{RA})=\rho_{A}$ and $\tr_A(\rho_{RA})=\rho_{R}$. Let $\St(A)$ represent the set of quantum states on $A$ and $\Ch(A',A)$ represents the set of quantum channels from $A'$ to $A$. The identity operator and the identity channel are represented by $\mathbbm{1}$ and $\id$, respectively. For $|A| < \infty$, the maximally mixed state is $\pi_A=\frac{\mathbbm{1}}{|A|}$. A quantum channel has an associated unique Choi state $\Phi^{\n}= \id_R \otimes \n_{A' \to A}(\op{\Phi}_{RA'})$, where $\op{\Phi}_{RA'}=\frac{1}{d}\Sigma_{i,j} \ket{i}\bra{j}\otimes \ket{i}\bra{j}$ is a maximally entangled state with $d=\min \{|R|,|A'|\}$. $\Sc(A',A;B',B)$ represents the set of superchannels that map channels from $\Ch(A',A)$ to $\Ch(B',B)$. Every such superchannel can be realized by corresponding pre and postprocessing channels ($\mathcal{Q}^{\mathrm{pre}}_{B'\to A'R}$ and $\mathcal{Q}^{\mathrm{post}}_{AR\to B}$) assisted by a memory system $R$, i.e., $\Theta(\n)=\mc{Q}^{\mathrm{post}}_{RA \to B} \circ \id_R \otimes \n_{A' \to A} \circ \mc{Q}^{\mathrm{pre}}_{B' \to RA'}$~\cite{CDP08,Gou19}. We will often suppress the input and output subscripts when the Hilbert spaces of input and output channels are clearly mentioned. For a quantum channel $\mc{N}_{A'\to A}$ and a bipartite state $\rho_{RA'}$, $\mc{N}(\rho_{RA'}):=\id_R\otimes\mc{N}(\rho_{RA'})$. $\|X\|_p$ denotes the Schatten p-norm of an operator $X$. The fidelity and the purified distance between $\rho,\sigma\in\St(A)$ are defined as $F(\rho,\sigma):=\norm{\sqrt{\rho}\sqrt{\sigma}}_1^2$ and $\mathrm{P}(\rho,\sigma):=\sqrt{1-F(\rho,\sigma)}$ respectively.

\textit{State Divergences:} The Umegaki relative entropy and max-relative entropy of a state $\rho$ with respect to a positive semi-definite operator $\sigma$ are given by $D(\rho\|\sigma)=\tr(\rho \log \rho -\rho \log \sigma)$ and $D_{\max}(\rho\|\sigma)=\log \norm{\sigma^{-\frac{1}{2}}\rho \sigma^{-\frac{1}{2}}}_{\infty}$ respectively, if $\text{supp}(\rho) \subseteq \text{supp}(\sigma)$ and otherwise $+\infty$, where $\text{supp} (\rho)$ is the support of the operator $\rho$. The smoothed max-relative entropy is defined as $D_{\max}^{\varepsilon}(\rho\|\sigma)=\inf_{\tilde{\rho} \in \mathcal{B}^{\varepsilon}(\rho) }D_{\max}(\tilde{\rho}\|\sigma)$ for an error $\varepsilon \in [0,1)$, where the $\varepsilon$-ball around a state $\rho$ is defined as $\mathcal{B}^{\varepsilon}(\rho)=\left\{\tilde{\rho}\in \St :P(\rho,\tilde{\rho}) \le \varepsilon \right\}$. The Hypothesis testing relative entropy is defined as $D_h^{\varepsilon}(\rho \| \sigma)=-\log \inf_{\Lambda}\left\{\tr(\Lambda \sigma): 0 \le \Lambda \le \mathbbm{1},\tr(\Lambda \rho) \ge 1-\varepsilon\right\}$ where $\varepsilon \in [0,1)$. The sandwiched R\'enyi and Petz R\'enyi divergences of $\rho$ with respect to $\sigma$ are defined as ${D}_\alpha(\rho \| \sigma) \coloneqq \frac{1}{\alpha - 1} \ln \left( \Tr \left[ \left( \sigma^{\frac{1 - \alpha}{2\alpha}} \rho \, \sigma^{\frac{1 - \alpha}{2\alpha}} \right)^\alpha \right] \right)$ for all $\alpha \in [\frac{1}{2},1) \cup (1,\infty)$ and $\overline{D}_\alpha(\rho\|\sigma)\coloneqq \frac{1}{\alpha - 1} \ln \left( \Tr(\rho^\alpha \sigma^{1-\alpha})\right)$ for all $\alpha \in [0,1) \cup (1,2]$ respectively, if $\text{supp}(\rho) \subseteq \text{supp}(\sigma)$ and otherwise $+\infty$.

\textit{Channel Divergences:} Generalized channel divergence between two channels $\n_{A' \to A}$ and $\m_{A' \to A}$ is derived from corresponding state divergence as $\mathbf{D}[\n\|\m]=\sup_{\op{\psi} \in \St(RA')}\mathbf{D}(\id_R \otimes \n(\op{\psi})\|\id_R \otimes \m(\op{\psi}))$~\cite{Gou19}. It is sufficient to take the optimization over the pure states and the system $R$ can be taken to be isomorphic to system $A'$ due to state purification, data processing inequality and Schmidt decomposition theorem. The purified distance between channels $\n$ and $\m$ is defined as $P[\n,\m]=\sup_{\psi\in \St(RA')}P(\n_{A' \to A}(\psi), \m_{A' \to A}(\psi))$. It is monotonically non-increasing under the action of any superchannel as shown in Lemma~\ref{lemma:purified_monotone} in the Appendix~\ref{proof:conversion_distance}. Consider an $\varepsilon$-ball around the quantum channel $\n_{A' \to A}$ which is a ball enclosing a set of channels that are $\varepsilon$-close to $\n$, in terms of the channel purified distance, defined as $\mathcal{B}^{\varepsilon}[\n]=\{\m \in \Ch(A',A) :P[\n,\m] \le \varepsilon \}$. Then, the smoothed channel max-relative entropy is defined as $D_{\max}^{\varepsilon}[\n\|\m]=\inf_{\widetilde{\n} \in \mathcal{B}^{\varepsilon}[\n]} D_{\max}[\widetilde{\n}\|\m]$ for $\varepsilon \in [0,1)$~\cite{CMW16}. The $\varepsilon$-Hypothesis testing relative entropy of channels $\n$ and $\m$ for $\varepsilon \in [0,1)$ is $D_h^{\varepsilon}[\n\|\m]=\sup_{\psi \in \St(RA')}D_h^{\varepsilon}(\id_R\otimes \n_{A' \to A} (\psi)\|\id_R\otimes\m_{A' \to A}(\psi))$. The sandwiched R\'enyi divergence and the Petz R\'enyi divergence of channels $\n$ and $\m$ are defined as $D_\alpha[\n\|\m]=\sup_{\psi \in \St(RA')} D_\alpha(\id_R \otimes \n_{A' \to A}(\psi)\|\id_R \otimes \m_{A' \to A}(\psi))$ for all $\alpha \in [\frac{1}{2},1)\cup (1,\infty)$ and $\overline{D}_\alpha[\n\|\m]=\sup_{\psi \in \St(RA')} \overline{D}_\alpha(\id_R \otimes \n_{A' \to A}(\psi)\|\id_R \otimes \m_{A' \to A}(\psi))$ for all $\alpha \in [0,1) \cup (1,2]$, respectively.

\textit{Assumption on the Hamiltonian:} In this work, given a system $A$ with Hamiltonian $H_A$ and any reference $R$ representing the memory, we will assume that the system $R$ has a trivial Hamiltonian~\cite{BGD26,BGD26a}, and furthermore, between the actions of the pre and postprocessing channels, there is no Hamiltonian interaction between the system and the reference. In other words, the Hamiltonian structure is assumed to be $H_{RA}=\mathbbm{1}_R\otimes H_A$.

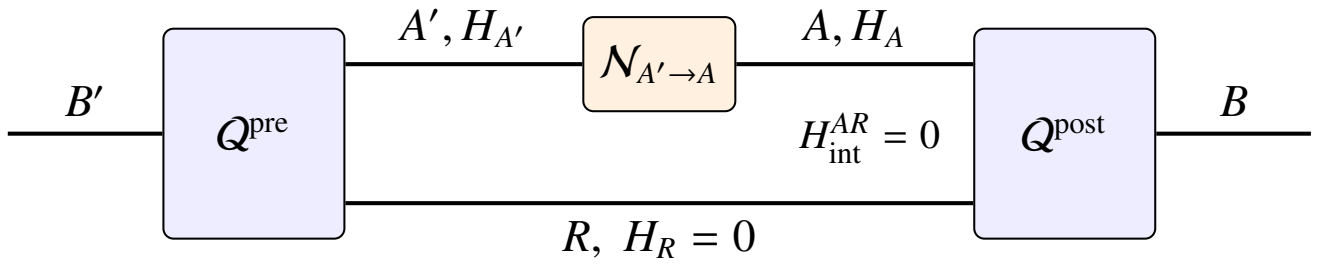
\begin{figure}[t]
\centering
\resizebox{\columnwidth}{!}{%
\begin{tikzpicture}[
    >=Latex,
    font=\small,
    wire/.style={thick},
    process/.style={
        draw,
        rounded corners=2pt,
        minimum width=1.25cm,
        minimum height=1.45cm,
        fill=blue!7
    },
    channel/.style={
        draw,
        rounded corners=2pt,
        minimum width=1.05cm,
        minimum height=0.65cm,
        fill=orange!12
    }
]

\node[process] (pre) at (0,0)
    {$\mathcal Q^{\mathrm{pre}}$};

\node[process] (post) at (5.6,0)
    {$\mathcal Q^{\mathrm{post}}$};

\node[channel] (channel) at (2.8,0.48)
    {$\mathcal N_{A' \to A}$};

\draw[wire]
    (-1.7,0) -- (pre.west)
    node[midway,above] {$B'$};

\draw[wire]
    (post.east) -- (7.3,0)
    node[midway,above] {$B$};

\draw[wire]
    ($(pre.east)+(0,0.48)$) --
    (channel.west)
    node[midway,above] {$A', H_{A'}$};

\draw[wire]
    (channel.east) --
    ($(post.west)+(0,0.48)$)
    node[midway,above] {$A, H_A$};

\draw[wire]
    ($(pre.east)+(0,-0.48)$) --
    ($(post.west)+(0,-0.48)$)
    node[midway,below] {$R,\;H_R=0$};

\node[font=\footnotesize] at (4.25,-0.03)
    {$H_{\mathrm{int}}^{AR}=0$};
\end{tikzpicture}%
}
\caption{Circuit representation of a superchannel with preprocessing $\mathcal Q^{\mathrm{pre}}$ and postprocessing $\mathcal Q^{\mathrm{post}}$. Between these operations, the reference memory $R$ has a trivial Hamiltonian and does not interact with system $A$, so that $H_{A'R}=H_{A'}\otimes \mathbbm{1}_R$ and $H_{AR}=H_A\otimes \mathbbm{1}_R$. }
\label{fig:superchannel-hamiltonian}
\end{figure}

\section{A review of the resource theory of athermality}\label{sec:rt_framework}
Given a class of physical objects, such as quantum states or channels, a resource is a physical property, for example, entanglement, coherence, or signaling, that provides an advantage in some operational task, such as communication or work extraction. A resource theory provides a systematic framework for studying such properties under a prescribed class of transformations~\cite{TR19,CFS16}. It is specified by a set of free objects $\mc{F}$, which are assumed to be freely available, and a set of free operations $\mc{O}$, representing the transformations allowed within the operational setting. The resource content of an object is quantified by a function $f:\mc{S}\rightarrow \mathbbm{R}_{\geq 0}$~\cite{GS23}, where $\mc{S}$ denotes the set of all objects. This function should be a monotone under the action of free operations, i.e., $f(A)\geq f(\Lambda(A))~\forall A\in\mc{S},\ \Lambda\in\mc{O},$ and is called faithful when $f(A)=0$ if and only if $A\in\mc{F}$. Consistency of the resource theory requires that free operations cannot generate resource from free objects, for $A\in\mc{F},\quad \Lambda\in\mc{O} \quad\Rightarrow~\Lambda(A)\in\mc{F},$ a constraint often referred to as the golden rule of resource theories~\cite{CG19,FL20}. Different choices of the set of free operations $\mc{O}$ therefore provide different operational perspectives on the same underlying resource.

\subsection{State athermality}\label{sec:resource_theory_a}
A quantum system in state $\rho_A$ and Hamiltonian $H_A$ that is weakly coupled with a bath at inverse temperature $\beta$, thermalizes to the Gibbs state or the thermal state, given by $\gamma^\beta_A=e^{-\beta H_A} / Z^\beta_A$ where $Z^\beta_A = \tr(e^{-\beta H_A})$ is the partition function. Any state that is not the Gibbs state in this setting is an athermal state. Athermality has been characterized as a resource in quantum thermodynamics~\cite{JWZ+00,HO13,BHO+13,BHN+15,Gou22} since we extract useful work from an athermal state as it thermalizes to the thermal state\cite{SSP14,RAR+11}. Since athermality of a system is defined with respect to a thermal state, the resource is usually specified by $(\rho,\gamma^\beta)$.

Given a set of free objects, the largest possible set of free operations are the resource non-generating operations. For athermality, these are the \textit{Gibbs-preserving operations} (GPOs) which leaves the Gibbs state invariant, $\Lambda(\gamma^\beta)=\gamma^\beta$. Note that, in the infinite-temperature limit $\beta \to 0$, the Gibbs state becomes maximally mixed, i.e. $\gamma^\beta=\pi$, and thus GPOs reduce to unital channels.

GPOs are generally not energy preserving operations, and in thermodynamic setting, such operations may not be free in an operational sense. In order to characterize the general form of an energy preserving operation, we note that appending a non-interacting system in Gibbs state $\gamma^{\beta}$, applying an energy conserving unitary channel $\mc{U}$, and tracing out a subsystem, are operations that do not cost thermodynamic work. The most general form for such operations, called the  \textit{thermal operations} (TOs) \cite{HO13,BHO+13,BHN+15}, can therefore be given as
\begin{equation}
    \Lambda(\rho_{A'})=\tr_B \left(\mc{U}_{A'B' \to AB}\left(\rho_{A'} \otimes \gamma^{\beta}_{B'}\right)\right).
\end{equation}
Apart from being Gibbs-preserving, thermal operations are also covariant with respect to the time-translation operation. A channel $\Lambda_{A'\to A}$ is time-covariant if for $\mc{U}^{A}_t(\rho_A) = e^{-iH_At}\rho_A e^{iH_At}$, we have  $\mc{U}^{A}_t\circ\Lambda = \Lambda\circ\mc{U}^{A'}_t$. Under the standard assumption of no interaction between the system and any reference (non-interacting Hamiltonians), time-covariance of a quantum channel implies that the channel is also completely time-covariant: $(\id\otimes\n)\circ \U_{A'R}=\U_{AR}\circ(\id\otimes \n)$.

A time-covariant channel can be implemented without any external timing information throughout the evolution of a physical system. In the preparation of a system using a sequence of control pulses, if the pulses do not commute with the system Hamiltonian, the timing and duration of the pulses matter, constituting a quantum resource~\cite{JB03,Jan05,MS16}. The time-translation symmetry also plays an important role in open quantum-system dynamics, where such an assumption is called the secular approximation or the rotating wave approximation~\cite{BP07,LKM17}. 

A time-covariant operation that is also Gibbs-preserving is called a \textit{Gibbs-preserving covariant operation} (GPCO)~\cite{CSHO15}. These channels have also been referred to as enhanced thermal operations~\cite{CSHO15,DDH21}. For qubits, state transformations possible under TOs and GPCOs coincide, whereas in higher dimensions there exist transformations achievable by GPCOs but not by TOs~\cite{CSHO15}.  Both TOs and GPCOs are not capable of creating coherence between energy eigenspaces since they respect time-translation symmetry. The states without coherence between energy eigenspaces are called energy-incoherent or quasi-classical states. An important result in this case is that any transformation between quasi-classical states possible under GPOs is also possible under a TO~\cite[Theorem 17.4]{Gou25}. 

The state transformations under the free operations constitute the central question of resource theory of athermality. Since characterizing all pairwise conversions is generally difficult, a useful simplification is to choose a standard athermality resource and study conversions between an arbitrary athermality resource and the standard athermality resource. A pure state has energy but no entropy so it accounts for the available amount of work \cite{BHO+13}. Therefore, the energy eigenstate $\op{E_{max}}$ corresponding to the maximum eigenvalue of the Hamiltonian is an ideal candidate for the standard athermality state. But there are infinitely many choices of the Hamiltonian implying existence of that many possible athermal resources as the standard athermality resource. Therefore, fixing a Hamiltonian is necessary to remove the ambiguity. We choose the Hamiltonian that minimizes the energy, the trivial Hamiltonian ($H\propto\mathbbm{1}$) and thus the standard athermality resource is $(\op{0},\pi)$ for a $d$-dimensional system and $\pi=\frac{\mathbbm{1}}{d}$. 

The athermality resources $(\op{0},\pi)$ and $(\op{0},\tau_m)$, with
\begin{equation}
\tau_m=\frac{1}{m}\op{0}+\left(1-\frac{1}{m}\right)\op{1},
\end{equation}
are freely interconvertible under GPOs \cite{Gou25} and since both states are quasi-classical, they are also interconvertible under TOs \cite[Theorem 17.4]{Gou25} and thereby, under GPCOs \cite{WW19s,Gou22}. Note that $(\op{0}, \tau_m)$ is a qubit athermality resource and thus provides a convenient qubit representation of the standard athermality resource.

The cost of transformations between athermality resources under free operations $\mc{O}$ is quantified by the conversion distance, defined as
\begin{equation}
    d_{\mc{O}}((\rho,\gamma^{\beta}_1) \to (\sigma,\gamma^{\beta}_2))= \min_{\Lambda \in \mc{O}} \frac{1}{2}\|\sigma - \Lambda(\rho)\|_1.
\end{equation}
The conversion of $(\rho,\gamma^{\beta})$ to the standard unit $(\op{0},\tau_m)$, up to an error $\varepsilon$, under a free operation is characterized by the distillation yield $\mathrm{Dist}^{\varepsilon}(\rho,\gamma^{\beta})$ of the athermality resource, given by
\begin{equation}
    \mathrm{Dist}^{\varepsilon}(\rho,\gamma^{\beta}) = \log \sup_{m } \{m: d_{\mc{O}}((\rho, \gamma^{\beta}) \to (\op{0}, \tau_m) \le \varepsilon\}.
\end{equation}
When free operations $\mc{O}$ are GPOs, this one-shot distillation yield is given by the $\varepsilon$-Hypothesis testing relative entropy $D^{\varepsilon}_H(\rho\| \gamma^{\beta})$ \cite{WW19s,Gou22}.

The cost of creating a resource $(\rho,\gamma^\beta)$ up to an error $\varepsilon$, using the standard unit $(\op{0},\tau_n)$ is given by the formation cost $\mathrm{Cost}^{\varepsilon} (\rho,\gamma^{\beta})$, defined as
\begin{align}
  \mathrm{Cost}^{\varepsilon} (\rho,\gamma^{\beta})=  \log \inf_{n} \{ n: d_{\mc{O}}((\op{0}, \tau_n)\to (\rho,\gamma^{\beta})) \le \varepsilon\}.
\end{align}
When $\mc{O}=$GPOs, we have  $\mathrm{Cost}^{\varepsilon} (\rho,\gamma^{\beta})=D^{\varepsilon}_{\max}(\rho\| \gamma^{\beta})$\cite{WW19s,Gou22}. Here, the smoothing of the max-relative entropy is with respect to the trace distance, instead of the purified distance used in the preliminaries.

In the asymptotic limit of infinite i.i.d. copies of the resource, $\varepsilon$-Hypothesis testing relative entropy and smoothed max-relative entropy are equal to the Umegaki relative entropy $D(\rho\|\gamma^{\beta})$ due to asymptotic equipartition property~\cite{TCR09}. Therefore, the resource theory of athermality is asymptotically reversible under GPOs \cite{WW19s,Gou22}.

The quantity $ F^{\beta}(\rho)=\frac{1}{\beta}D(\rho\|\gamma^{\beta})$  is the free energy of state $\rho$, which is the maximum work that can be extracted from state $\rho$, where $\beta$ is the inverse temperature. Along with the free energy, a family of sandwiched R\'enyi free energies cannot increase under the free operations. Therefore, they are resource monotones in the resource theory of athermality and their values constrain the state transitions which are possible. This set of conditions for state transitions is called the family of second laws \cite{BHN+15}. The family of sandwiched R\'enyi free energies is defined as
\begin{equation}
    F^\beta_\alpha(\rho)=\frac{1}{\beta} D_\alpha(\rho\Vert\gamma^\beta)
\end{equation}
for all $\alpha \in[\frac{1}{2},1) \cup(1,\infty)$. The limits $\alpha \to \{1, \infty\}$ correspond to the free energy $F^{\beta}$ and max-free energy $F^{\beta}_{\max}$ respectively. 

Unlike GPOs, TOs and GPCOs respect time-translation symmetry and therefore cannot create coherence between distinct energy eigenspaces~\cite{FOR15}. When free operations $\mc{O}$ are GPCOs or TOs, the one-shot distillation yield of an athermality resource $(\rho,\gamma^{\beta})$ is given by $D^{\varepsilon}_H(\mc{P}_H(\rho)\| \gamma^{\beta})$ \cite{Gou22,HO13}, where $\mc{P}_H$ is a pinching channel with respect to the Hamiltonian eigenbasis. We will revisit Pinching channels in Section~\ref{sec:gibbs-embed}.  On the other hand, the one-shot formation cost of a quasi-classical athermality resource $(\bar{\rho},\gamma^\beta)$ under thermal operations is given by $\mathrm{Cost}^{\varepsilon} (\bar{\rho},\gamma^{\beta})=D_{\max}^\varepsilon(\bar{\rho},\gamma^\beta)$~\cite{HO13}. Therefore, the resource theory is reversible for quasi-classical states under TOs and GPCOs \cite{BHO+13,HO13,BHN+15,Gou22}. Using an asymptotically negligible sublinear amount of athermality resource and closed TOs, which is formed by closure of the set of TOs, the asymptotic reversibility of resource theory is achievable for pure states as well \cite{Gou22}.

\subsection{Dynamical athermality}\label{sec:dynam_atherm}
Similar to the resource theory of state athermality, dynamical resource theory is an attempt to characterize the thermodynamic utility of a quantum channel under an operational setting. This would naturally lead us to study the thermodynamic cost of conversion  between quantum channels under some thermodynamically free superchannels. This field has seen an increasing amount of interest in last few years~\cite{NG15,FBB19,BGC+26,BGD26,BGD26a}. A natural contender for quantifying thermodynamic resource of a channel is the maximum increase in the free energy under the action of the said channel. This forms the basis of the work in~\cite{NG15,FBB19} which quantify the thermodynamic resource required to apply a channel $\n$ on a system in contact with a bath.

An alternative point of view on the resource content of a channel is the maximum amount of work that can be extracted from its output, compared to the output of an \textit{absolutely thermal channel} $\mc{T}^{\beta}_{A'\to A}(\rho) = \gamma^\beta_A~~ \forall \rho\in\St(A')$. Given a system in contact with a bath at temperature $\beta^{-1}$, $\mc{T}^\beta$ is the natural channel that acts on the system, and the output of any other channel $\n$ can be used to extract work~\cite{BGD26,BGD26a}. This maximum extractable work from a channel output, while accounting for the correlations with a reference state, can be quantified by the free energy of the channel $\n$ defined as $F^\beta[\n]:=\beta^{-1}D[\n\|\mc{T}^\beta]$. The private randomness capacity~\cite{BD26} of a channel $\mathcal{N}$ is related to its free energy as
$P_{\mathrm{rand}}[\mathcal{N}] = \lim_{\beta\to 0^+} \beta F^\beta[\mathcal{N}]$.
When the output Hamiltonian is fully degenerate we have $P_{\mathrm{rand}}[\mathcal{N}] = \beta F^\beta[\mathcal{N}]$ at every inverse temperature $\beta>0$~\cite{BGD26a}. For arbitrary output Hamiltonians, $\beta F^\beta[\mathcal{N}]/2$ upper-bounds the unassisted entanglement transmission capacity $Q[\mathcal{N}]$~\cite{Llo97,Sho03} per use and equals the optimal asymptotic rate at which Gibbs-preserving superchannels can distill noiseless qubit channels from $\mathcal{N}$~\cite{BGD26}.

Free energy is a monotone of the dynamical resource theory where the free object is the unique channel $\mc{T}^\beta$. Similar to the state athermality, a channel athermality resource is denoted by $(\n,\mc{T}^{\beta})$. In such a resource theory, all unitary channels are equally resourceful, and have the maximum free energy, that is for all unitary channels $\mathcal{U}_1$ and $\mathcal{U}_2 \in \Ch(A',A)$, we have $F^\beta[\mathcal{U}_1]=F^\beta[\mathcal{U}_2]\ge F^\beta[\n]$ $\forall~\n\in \Ch(A',A)$. Due to this equivalence, any unitary channel can be used as a standard athermality resource with respect to which we define the distillation and formation tasks. The choice made in~\cite{BGD26} is to consider $(\id_n,\mathcal{R}^\pi)$ as the standard resource unit, which corresponds to trivial output Hamiltonian. Here $\id_n$ is the identity channel on an $n$-dimensional system and $\mc{R}^\pi(\rho_{A'})=\pi_A$ is a completely depolarizing channel that replaces input state with a maximally mixed state $\pi_A$. Free energy of a unitary channel is minimum when the output Hamiltonian is trivial. This makes the choice of the standard unit unique. Note that the distillation task under this resource theory is exactly the unitary distillation~\cite{RT21,YZG+20} under thermodynamic constraints.

If we take the free operations to be the largest class of resource non-generating superchannels, namely the Gibbs-preserving superchannels (GPS) $\Theta^\beta(\mc{T}^\beta_{A'\to A})=\mc{T}^\beta_{B'\to B}$, the distillation yield and the formation cost of a channel in one-shot are given by $\frac{1}{2}D^{\varepsilon^2}_{h}[\n\|\mc{T}^\beta]$ and $\frac{1}{2}D^\varepsilon_{\max}[\n\|\mc{T}^\beta]$ respectively~\cite{BGD26}. Due to the asymptotic equipartition properties for the quantum channel relative entropy functions \cite{CMW16,FGR26}, this dynamical resource theory is asymptotically reversible under GPS.

An operationally relevant notion of a free superchannel must restrict the class of resource non-generating operations (GPS in our case) to the superchannels that can be implemented via operationally free pre and postprocessing channels, and should also account for the cost of quantum memory in the given setting. In this work, we restrict the Gibbs-preserving superchannels of~\cite{BGD26} to those that can be implemented with time translation covariant pre and postprocessing. We show that, under this restriction, pinched channels can be interconverted reversibly in the limit of many uses. These channels are obtained by measuring the input and output energies and discarding the outcomes. When both Hamiltonians are nondegenerate, their action is fully described by classical transition probabilities between energy eigenstates.

\section{Components of dynamical athermality}\label{sec:gibbs-embed}
In this section, we study how the quantum and classical properties of a channel $\n$ contribute to its athermality $F^\beta[\n]$. For states, the relative entropy with respect to the Gibbs state admits the decomposition~\cite{LJR15,SCL+19,Gou22}
\begin{equation}\label{eq:state-decom}
    D(\rho\|\gamma^{\beta}) = D(\rho\|\mc{P}_H(\rho))+D(\mc{P}_H(\rho)\|\gamma^{\beta}),
\end{equation}
where $\mc{P}_H(\rho)=\sum_i \Pi_{E_i}\rho\Pi_{E_i}$ and $\Pi_{E_i}$ projects onto the eigenspace corresponding to the distinct energy $E_i$. Writing $\bar{\rho}=\mc{P}_H(\rho)$ and $C(\rho)=D(\rho\|\bar{\rho})$, we recover the relation discussed in the introduction, $F^\beta(\rho)=\beta^{-1}C(\rho)+F^\beta(\bar{\rho})$. The first term is the contribution from coherence between distinct energy eigenspaces, as quantified by the relative entropy of time-translation asymmetry~\cite{LJR15}. The second term is the free energy of the pinched state. For a nondegenerate Hamiltonian, it depends only on the energy populations and is related, through Gibbs-embedding, to the resource of non-uniformity (see Appendix~\ref{app:gibbs-embed}).

In Subsection~\ref{sec:dyn_ather_compon}, we study how a channel's ability to detect, preserve, and generate coherence between distinct energy eigenspaces contributes to its athermality. Two channels with the same transition probabilities between input and output energy eigenstates can have different free energies. Measuring the energy at both the input and the output and discarding the outcomes yields the pinched version of the channel, whose coherence-processing ability between distinct energy eigenspaces vanishes. We derive bounds on the loss of athermality due to these measurements. When both Hamiltonians are nondegenerate, the pinched channel is fully described by a classical stochastic matrix. In Subsection~\ref{sec:gibbs_pinched}, we use a dynamical Gibbs-embedding to relate the athermality of these channels to the classical resource theory of non-uniformity.

\subsection{Coherence processing ability of a channel}\label{sec:dyn_ather_compon}
The decomposition of state athermality into the classical resource of non-uniformity and the quantum resource of coherence motivates a similar search for a quantum and classical component of the dynamical athermality resource as quantified in~\cite{BGD26}. As we have seen, the free energy of a channel $\n_{A'\to A}$ is given in terms of the channel relative entropy $F^\beta[\n]=\beta^{-1}D[\n\|\mc{T}^\beta]$. A simple application of the decomposition of the state athermality gives us the following relation for an arbitrary channel $\n$
\begin{align}\label{eq:coher-destr}
    D[\n\|\mathcal{T}^\beta]\le D[\mathcal{P}_{H_A}\circ\n\|\mathcal{T}^\beta]+D[\n\|\mathcal{P}_{H_A}\circ\n].
\end{align}
Channels of the form $\mc{P}_{H_A}\circ\n\equiv\overline{\n}$ are coherence destroying channels in the energy basis~\cite{LHL17}, and they satisfy $\mc{P}_{H_A}\circ\overline{\n}=\overline{\n}$. One can show that all coherence destroying channels in energy eigenbasis are of this form. These channels are a subset of the creation-incoherent (CI) channels studied in~\cite{TEZ+19} in a resource theoretic framework. The quantity $D[\n\|\mathcal{P}_H\circ\n]$ can be seen as a measure of coherence preservation ability of a channel, and we denote it by $\mathrm{C}_1[\n]$. The Lemma below advocates this definition.
\begin{lemma}\label{lem:coh-preser}
The coherence preservation ability of a channel is the minimum distance, in terms of channel relative entropy, from the set of all coherence destroying channels, that is, given an arbitrary channel $\n_{A'\to A}$, and output Hamiltonian $H_A$, we have
    \begin{align}
        \mathrm{C}_{1}[\n]:=& D[\n\| \mc{P}_{H_A}\circ \n] \\
        =& \inf_{\m \in \Ch(A', A)}D[\n\| \mc{P}_{H_A}\circ \m].
    \end{align}
\end{lemma}
\begin{proof}
Recall that for $H=\sum_iE_i\Pi_{E_i}$, $\mathcal{P}_H(\rho)=\sum_i\Pi_{E_i}\rho\Pi_{E_i}$ and  $\sum_i\Pi_{E_i}=\mathbbm{1}$. For any two states $\rho$ and $\sigma$, we have $\tr(\rho \log \mc{P}_H(\sigma))=\tr(\mc{P}_H(\rho) \log \mc{P}_H(\sigma)) $. Using this relation, we can show that
\begin{align}\label{eq:pinching-decom}
D(\rho\|\mc{P}_H(\sigma))=D(\rho\|\mc{P}_H(\rho))+D(\mc{P}_H(\rho)\|\mc{P}_H(\sigma)).
    \end{align}
Given a system $RA$ where the $R$ is a reference, and the Hamiltonian is $H_{RA}=\mathbbm{1}_R\otimes H_{A}$, the pinching channel $\mathcal{P}_{H_{RA}}$ is given by $\id_R\otimes~\mathcal{P}_{H_A}$. For any two quantum channels $
\n_{A'\to A}$ and $\m_{A'\to A}$, and an arbitrary input state $\psi_{RA'}$, Equation~\eqref{eq:pinching-decom} gives the following,
\begin{align}
    D\Big(&\id_R \otimes \n(\psi)\|\id_R \otimes(\mc{P}_{H_A} \circ \m) (\psi)\Big) \nonumber\\
    &=D\Big(\id_R \otimes \n(\psi)\|\id_R \otimes(\mc{P}_{H_A} \circ \n) (\psi)\Big)\nonumber \\
    &\quad +D\Big(\id_R \otimes (\mc{P}_{H_A} \circ\n)(\psi)\|\id_R \otimes (\mc{P}_{H_A} \circ \m )(\psi)\Big).
\end{align}
Using the non-negativity of relative entropy, we have
\begin{align}
    D\Big(\id_R \otimes \n(\psi)\|&\id_R \otimes(\mc{P}_{H_A} \circ \m) (\psi)\Big)\nonumber\\
    &\ge D\Big(\id_R\otimes\n(\psi)\|\id_R\otimes (\mc{P}_{H_A} \circ \n )(\psi)\Big).
\end{align}
Optimizing over the input states on both sides gives us the relation $D[\n\|\mc{P}_{H_A} \circ \m]\ge D[\n\|\mc{P}_{H_A} \circ \n]$ for any channel $\m_{A'\to A}$. This proves the Lemma.
\end{proof}
The coherence preservation ability provides an upper bound on the difference between the free energy of a channel $\n_{A' \to A}$ and its coherence destroying counterpart $\mc{P}_{H_A}\circ\n$ as follows.
\begin{align}
    0 \le F^\beta[\n]-F^\beta[\mc{P}_{H_A}\circ\n]\le \beta^{-1}\mathrm{C}_1[\n].
\end{align}
The lower bound follows from the monotonicity of the relative entropy under post-processing. Coherence destroying maps $\mc{P}_{H_A}\circ \n$ can detect the coherence in the energy eigenbasis of the input state and therefore cannot be thought of as classical stochastic channel. Below, we define channels that do not detect or create coherence in the energy eigenbasis which we call pinched channels.
\begin{definition}
    A channel $\n^P_{A'\to A}$ is called a pinched channel if    $\n^P\circ \mc{P}_{H_{A'}}=\mc{P}_{H_A}\circ\n^P=\n^P$.
\end{definition}
A given channel $\n^P_{A'\to A}$ is a pinched channel iff there exists a channel $\n_{A'\to A}$ such that $\n^P=\mc{P}_{H_A}\circ\n\circ\mc{P}_{H_{A'}}$. This shows that a pinched channel is the output of a pinching superchannel $\Theta_P \in \Sc(A',A;A',A)$ defined as 
\begin{align}
\Theta_P(\cdot)= \mc{P}_{H_A} \circ (\cdot) \circ \mc{P}_{H_{A'}}.  
\end{align}
We will denote a pinched channel with a superscript $P$, where it will be understood as $\n^P=\Theta_P(\n)$ for a channel $\n$. Clearly, such channels do not detect or create any coherence, and for nondegenerate input and output Hamiltonian, they have been studied in~\cite{SCG20} in a resource theoretic framework, where $\Theta_P$ is a free operation.

Time-translation covariant channels $\mc{E} \in \Ch(A',A)$, s.t. $\mc{E}\circ\mc{U}_t=\mc{U}_t\circ\mc{E}$, commute with the pinching channels, i.e. $\mc{E}\circ\mc{P}_{H_{A'}}=\mc{P}_{H_A}\circ\mc{E}$. As a result, $\mc{P}_{H_A}\circ \mc{E}$ is a pinched channel $\mc{E}^P$, and the expression~\eqref{eq:coher-destr} for time-covariant channel $\mc{E}$ can be written as
\begin{align}\label{eq:cov-pinched-ineq}
   D[\mc{E}\|\mc{T}^\beta]\le D[\mc{E}^P\|\mc{T}^\beta]+D[\mc{E}\|\mc{E}^P].
\end{align}
The relative entropy $D[\mathcal{N}\|\mathcal{N}^P]$ measures the ability of the channel $\mathcal{N}$ to detect and generate coherence in the energy eigenbasis, given any input state. We formally define two notions of coherence processing ability of a channel as follows. 
\begin{definition}[Coherence processing ability]
    Given an arbitrary channel $\mathcal{N}_{A'\to A}$, its coherence processing ability $\mathrm{C}_2[\n]$ in the energy eigenbasis is defined as
    \begin{align}
        \mathrm{C}_2[\n]&:=D[\n\|\n^P] \\&
        = \sup_{\psi\in \St(RA')}D(\id_R\otimes\n(\psi_{RA'})\|\id_R\otimes\n^P(\psi_{RA'})),
    \end{align}
    where $\n^P_{A'\to A}=\Theta_P(\n)$ is the pinched counterpart of $\n_{A'\to A}$.
    
    The optimized coherence processing ability $\mathrm{C}[\n]$ of the channel $\n_{A'\to A}$  is defined as 
    \begin{align}
        \mathrm{C}[\n]&:=\inf_{\m\in \Ch(A',A)}D[\n\|\Theta_P(\m)].
    \end{align}
\end{definition}
A channel $\mc{E}_{A'\to A}$ is said to be coherence non-activating in energy basis~\cite{LHL17} if it satisfies the condition $\mc{P}_{H_A}\circ\mc{E}=\mc{E}^P$. As we have seen, time-covariant channels satisfy this condition. Clearly, for such channels we have $\mathrm{C}_1[\mc{E}]=\mathrm{C}_2[\mc{E}]$. Also from Lemma~\ref{lem:coh-preser}, it follows that for these channels we have
\begin{align}
    \mathrm{C}_{2}[\mc{E}]=\inf_{\mc{Q} \in \Ch(A',A)}D[\mc{E}\|\Theta_P(\mc{Q})].
\end{align}
As a result, for a time-covariant channel $\mc{E}_{A'\to A}$, we have $\mathrm{C}_1[\mc{E}]=\mathrm{C}_2[\mc{E}]=\mathrm{C}[\mc{E}]$. Using this result and Eq.~\eqref{eq:cov-pinched-ineq}, we get an upper bound on the difference between the free energy of the non-activating channel $\mc{E}$ and its pinched counterpart in terms of its optimized coherence processing ability, 
\begin{align}\label{eq:cov-free-diff}
    0\le F^\beta[\mc{E}]-F^\beta[\mc{E}^P]\le \beta^{-1}\mathrm{C}[\mc{E}],~\text{when}~\mc{P}_{H_A}\circ\mc{E}=\mc{E}^P.
\end{align}

For nondegenerate input and output Hamiltonians, we have seen that the pinching channel is the completely dephasing channel. In such scenarios, quantities like $\mathrm{C}_2[\n]$ and $\mathrm{C}[\n]$ for arbitrary quantum channel $\n$  have been studied, e.g. in~\cite{SCG20}. 

From the properties of the relative entropy of channels, we see that both $\mathrm{C}_2[\n]$ and $\mathrm{C}[\n]$ vanish if and only if $\n_{A'\to A}$ is a pinched channel, that is $\n=\n^P$. Furthermore, $\mathrm{C}_2[\n]$ is a non-increasing function under the action of a special class of superchannels that we call the time-covariant superchannels, defined below.
\begin{definition} \label{def:cov_sc}
    A superchannel $\Theta_c\in\Sc(A',A;B',B)$ is called a time-covariant superchannel if it can be expressed in terms of pre and postprocessing by time-covariant channels, that is, for a given channel $\n_{A'\to A}$, we have
    \begin{align}
        \Theta_c(\n)=\mc{Q}^{\mathrm{post}}_{RA \to B} \circ (\id_R \otimes \n) \circ \mc{Q}^{\mathrm{pre}}_{B' \to RA'},
    \end{align}
    where $\mc{Q}^{\mathrm{pre}}_{B' \to RA'}$ and $\mc{Q}^{\mathrm{post}}_{RA \to B}$ are time-covariant channels.  We denote the set of all time-covariant superchannels defined above as $\mathrm{COV}(A',A;B',B)$. 
\end{definition}
Composition of two time-covariant channels is also a time-covariant channel. It follows that given a time-covariant channel $\mathcal{E}_{A'\to A}$ and the assumed Hamiltonian structure $H_{AR}=H_A\otimes\mathbbm{1}_R$ and $H_{A'R}=H_{A'}\otimes\mathbbm{1}_R$, $\Theta_c(\mathcal{E})$ is also a time-covariant channel for any given time-covariant superchannel $\Theta_c\in \mathrm{COV}(A',A;B',B)$. This is due to the fact that, under the Hamiltonian structure, the channel  $\id_R\otimes~\mathcal{E}$ is time-covariant. 

Using these properties of time-covariant superchannels, we now show the monotonicity of $\mathrm{C}_2[\n]$.
\begin{lemma}
    Given an arbitrary channel $\n_{A'\to A}$, its coherence processing ability $\mathrm{C}_2[\n]$ is non-increasing under the action of a time-covariant superchannel $\Theta_c$, i.e. $\mathrm{C}_2[\Theta_c(\n)]\le \mathrm{C}_2[\n]$.
\end{lemma}
\begin{proof}
Given a system $RA$ where $R$ is a reference, with Hamiltonian $H_{RA}= \mathbbm{1}_R \otimes H_A$, the corresponding pinching channel is given by $\id_R \otimes \mc{P}_{H_A}$. For a time-covariant superchannel $\Theta_c\in\mathrm{COV}(A',A;B',B)$ with time-covariant pre and postprocessing channels $\mc{Q}^{\mathrm{pre}}_{B'\to RA'}$ and $\mc{Q}^{\mathrm{post}}_{RA\to B}$ respectively, we have
\begin{align}
&\mc{Q}^{\mathrm{post}}_{RA \to B} \circ (\id_R \otimes \mc{P}_{H_A})= \mc{P}_{H_B } \circ \mc{Q}^{\mathrm{post}}_{RA \to B} \\
\text{and}~~~ &\mc{Q}^{\mathrm{pre}}_{B' \to RA'} \circ \mc{P}_{H_{B'}}= (\id_R \otimes \mc{P}_{H_{A'}}) \circ \mc{Q}^{\mathrm{pre}}_{B' \to RA'}.
\end{align}
As a result of the above relations, we have
\begin{align} \label{eq:cov_commut_pinch}
                \Theta_c \circ &\Theta_P^A(\n)\nonumber \\
                &= \mc{Q}^{\mathrm{post}}_{RA \to B} \circ (\id_R \otimes (\mc{P}_{H_A} \circ \n \circ \mc{P}_{H_{A'}}) )\circ \mc{Q}^{\mathrm{pre}}_{B' \to RA'} \\
                &= \mc{P}_{H_B} \circ \mc{Q}^{\mathrm{post}} \circ (\id_R \otimes \n) \circ \mc{Q}^{\mathrm{pre}} \circ \mc{P}_{H_{B'}}  \\
                &= \Theta_P^B \circ \Theta_c (\n).
\end{align}
In other words, we have $\Theta_c(\n^P)={\Theta_c(\n)}^P$ for any channel $\n_{A'\to A}$. Combining this with the monotonicity of relative channel entropy, we have 
\begin{align}
     \mathrm{C}_2[\n]  &= D[\n\|\n^P] \\
     &\ge D[\Theta_c(\n)\|\Theta_c(\n^P)] \\
     &=\mathrm{C}_2[\Theta_c(\n)].
\end{align}
\end{proof}    
We will now provide relations between the athermality resource in $\n$, given by the free energy $F^\beta[\n]$ and the resource measure of the coherence processing ability given by $\mathrm{C}_2[\n]$ and $\mathrm{C}[\n]$. We provide the proof of the following theorem in Appendix~\ref{proof:channel_decompose}.
\begin{theorem}\label{thm:channel_decompose}
For a given quantum channel $\n_{A'\to A}$, its pinched version $\n^P_{A'\to A}=\Theta_P(\n)$, and the absolutely thermal channel $\mathcal{T}^\beta_{A'\to A}$, we have the following relations
\begin{align}
-\tiny{\dfrac{1}{\beta}}D_{\max}[\mc{T}^{\beta}\|\n^P] \le F^{\beta}[\n]-\beta^{-1}\mathrm{C}_2[\n] \le F^{\beta}_{\max}[\n^P],\label{eq:free-c2}\\
0\le F^\beta[\n]-\beta^{-1}\mathrm{C}[\n]\le F^\beta[\mc{P}_H\circ\n]\label{eq:free-c}.
\end{align}
As a direct consequence of these relations, we have 
\begin{align}\label{eq:free-ener-diff1}
    0\le F^\beta[\n]-F^\beta[\n^P]\le
    \min\begin{cases}
        \beta^{-1}\mathrm{C}_2[\n] + \Delta_1[\n]\\
        \beta^{-1}\mathrm{C}[\n]+ \Delta_2[\n]
    \end{cases},
\end{align}
where $\Delta_1[\n]=F_{\max}^\beta[\n^P]-F^\beta[\n^P]$ and $\Delta_2[\n]=F^\beta[\mc{P}_H\circ \n]-F^\beta[\n^P]$ are non-negative quantities.
\end{theorem}
The quantity $F^\beta[\mc{P}_H\circ\n]$ measures the work extractable (using the partial thermalization protocol described in the introduction) after an energy measurement is performed on the output of the channel $\n$. Similarly, $F^\beta[\n^P]$ is the extractable work when the energy measurement is performed both before and after the application of the channel. The above theorem, through Equation~\eqref{eq:free-c2} and \eqref{eq:free-c}, shows that the magnitude of the loss in the free energy of the channel due to these measurement operations is bounded in terms of the coherence processing ability $\mathrm{C}[\n]$ and $\mathrm{C}_2[\n]$ of the channel.  

Equation~\eqref{eq:free-ener-diff1} shows that pinching a channel under Gibbs-preserving superchannels can be used to extract work~\cite{BGD26}, and in the asymptotic limit, the extractable work is upper bounded in terms of its coherence processing ability,
\begin{align}
    \Delta W^\beta_{\mathrm{ext}}[\n\to\n^P]\le \beta^{-1}\mathrm{C}[\n]+\Delta_2[\n].
\end{align}

\subsection{Gibbs-embedding and the athermality of pinched channels}\label{sec:gibbs_pinched}
Coming back to the decomposition of state athermality described in Equation~\eqref{eq:state-decom}, we now focus on the second term $D(\mathcal{P}_{H_A}(\rho_A)\|\gamma^\beta_A)$ denoting the resource of quasi-classical states $\bar{\rho}=\mc{P}_H(\rho)$. It is well understood that the athermality of quasi-classical states $(\bar{\rho}_{A},\gamma^{\beta}_{A})$ is equivalent to the resource of non-uniformity $(p_X,\pi_X)$ where $p$ is a probability distribution, that is $(\bar{\rho}_A,\gamma^{\beta}_{A}) \sim (p_X,\pi_X)$~\cite{BHN+15}. This equivalence can be established through Gibbs-embedding channels $\mc{G}_{A \to X}$ (see Appendix~\ref{app:gibbs-embed} for detailed discussion) which converts a Gibbs state $\gamma^\beta_A$ into a maximally mixed state in a higher dimensional Hilbert space $X$, $\mc{G}(\gamma^{\beta}_{A})=\pi_X$. These channels transform a quasi-classical state into a probability distribution by simultaneously diagonalizing the state and the Gibbs state in the energy eigenbasis initially. Given a Gibbs-embedding channel $\mathcal{G}_{A\to X}$ there exists a channel denoted by $\mc{G}^*_{X \to A}$ that acts as the left inverse of $\mathcal{G}_{A\to X}$ when the domain is the quasi-classical states, that is $\mathcal{G}^*\circ\mathcal{G}(\bar{\rho})=\bar{\rho}$ for all quasi-classical states $\bar{\rho}$ in $A$. For a general state $\rho$ in $A$, we have $\mathcal{G}^*\circ\mathcal{G}(\rho)=\mc{P}_{H_A}(\rho)$. We see that the resource theory of athermality of quasi-classical states can be completely described by a classical resource theory of non-uniformity. As a result, the Equation~\eqref{eq:state-decom} can be seen as a decomposition of state athermality in terms of a classical (non-uniformity) and quantum (energy state coherence) resources.

A direct generalization of such a decomposition of state free energy to the case of channel athermality is Equation~\eqref{eq:coher-destr} in the previous section, which led us to the discussions on different coherence processing aspects of a quantum channel. In particular, Theorem~\ref{thm:channel_decompose} shows that for a channel $\n$, the coherence processing ability $\mathrm{C}_2[\n]$ and free energy of its pinched counterpart $F^\beta[\n^P]$ are two important aspects of its athermality. While $\mathrm{C}_2[\n]$ characterizes a quantum property of the channel $\n$, we will show in this section that the resource theory of pinched quantum channels is equivalent to a purely classical resource theory of stochastic matrices. To establish this fact, we define dynamical Gibbs-embedding of a quantum channel through what we call a Gibbs-embedding superchannel, which maps every channel to a stochastic map. We define a Gibbs-embedding superchannel $\Theta_{\mathcal{G}}\in \Sc(A',A;X',X)$ as follows.
\begin{align}
    \Theta_{\mathcal{G}}(\n)=\mathcal{G}\circ\n\circ\widetilde{\mathcal{G}}^*.
\end{align}
Here, the channel $\widetilde{\mathcal{G}}^*\in \Ch(X',A')$ is an inverse Gibbs-embedding channel with respect to the Hamiltonian $H_{A'}$ of the system $A'$ and $\mathcal{G}\in \Ch(A,X)$ is the Gibbs-embedding channel with respect to the Hamiltonian $H_A$ of the system $A$.

We also define its associated inverse superchannel $\Theta_{\mathcal{G}}^*\in \Sc(X',X;A',A)$ as
\begin{align}
    \Theta_{\mathcal{G}}^*(\m)=\mathcal{G}^*\circ \m\circ\widetilde{\mathcal{G}}.
\end{align}

From the definitions of a Gibbs-embedding channel and its associated inverse, it becomes clear that $\Theta_\mathcal{G} (\mathcal{T}^\beta)=\mathcal{R}^{\pi_D}$ and $\Theta_\mathcal{G}^*\circ \Theta_\mathcal{G} (\n)=\Theta_P(\n)$, and as a result, for pinched channels $\n^P$, we have $\Theta_\mathcal{G}^*\circ \Theta_\mathcal{G} (\n^P)=\n^P$.

The Gibbs-embedding channel and its associated inverse are both pinched channels in energy basis as shown in the following lemma, the proof of which is given in the Appendix~\ref{proof:gibbs-embed}.

\begin{lemma}\label{lem:gibbs-embed}
The Gibbs-embedding channel $\mathcal{G}_{A\to X}$ and its associated inverse $\mathcal{G}^*_{X\to A}$ are pinched channels in energy basis,
\begin{align}
    \mc{P}_{H_X}\circ \mc{G}_{A\to X}&=\mc{G}_{A\to X}\circ \mc{P}_{H_{A}}=\mc{G}_{A\to X}\\
    \text{and }~~ 
    \mc{P}_{H_{A}}\circ \mc{G}^*_{X\to A}&=\mc{G}^*_{X\to A}\circ \mc{P}_{H_{X}}=\mc{G}^*_{X\to A}.
\end{align}
Here, we have assumed that the output Hamiltonian of the Gibbs-embedding channel is trivial.
\end{lemma}
Using this Lemma and the monotonicity of channel relative entropy under the action of Gibbs-embedding superchannel and its associated inverse, we have the following equality
\begin{align}
D[\n^P\|\mathcal{T}^\beta]=D[\Theta_\mathcal{G}(\n^P)\|\Theta_\mathcal{G}(\mathcal{T}^\beta)]=D[\textbf{P}\|\mathcal{R}^{\pi_D}],
\end{align}
where $\textbf{P}$ is a stochastic map for nondegenerate Hamiltonians. The Gibbs-embedding reversibly maps each pinched channel and its thermal reference to a channel and a uniform-output reference respectively. For nondegenerate input and output Hamiltonians, this gives a classical resource theory of stochastic maps. With degeneracies, the same classical description applies to channels that are fully dephased in fixed energy eigenbases at both input and output.

\section{Resource theory of pinched channels}\label{sec:resource_theory}
In this section, we will study the athermality of pinched channels. In the discussions on the resource theory of channel athermality in Section~\ref{sec:dynam_atherm}, we saw that the free object is the unique absolutely thermal channel $\mathcal{T}^\beta$, and therefore, the largest class of free operations are the Gibbs-preserving superchannels $\Theta^\beta=\Theta:\Theta(\mc{T}^\beta_1)=\mc{T}^\beta_2$. However, if the resource set is the set of pinched channels, then, the largest class of free superchannels is defined as (see Lemma~\ref{lem:larget_sc_pin_pin} in Appendix~\ref{app:pin_pin}),
\begin{align}\label{eq:largest-pinch}
    \{\Theta: \Theta(\mc{T}^\beta_1)=\mc{T}^\beta_2,~~\Theta_P\circ\Theta\circ\Theta_P=\Theta\circ\Theta_P\}.
\end{align}
In this section, we will describe a resource theory of athermal pinched channels where the resource set is the set of pinched channels $\{\n^P\}$, free object is the absolutely thermal channel $\mc{T}^\beta$, and free operations are the Gibbs-preserving time-covariant superchannels (GPCSs) that form a subset of the resource non-generating superchannels defined in Equation~\eqref{eq:largest-pinch}. These are defined as follows.
\begin{align}
    \{\Theta: \Theta\in\mathrm{COV}(A',A;B',B),~~\Theta(\mc{T}_{A'\to A}^\beta)=\mc{T}^\beta_{B'\to B}\}.
\end{align}
The resource monotone (under both GPS and GPCS) is the family of dynamical free energies $F_\alpha[\n^P]=\beta^{-1}D_{\alpha}[\n^P\|\mc{T}^\beta]$, for $\alpha\in[\frac{1}{2},1)\cup(1,\infty)$. Note that the limits $\alpha \to \{1, \infty\}$ of the sandwiched R\'enyi free energy correspond to free energy $F^{\beta}$ and max-free energy $F^{\beta}_{\max}$ respectively.

We will show that the resource theory of athermal pinched channels is reversible under the Gibbs-preserving  time-covariant superchannels (GPCSs). 

To quantify the transformations between channels under the action of free superchannels, we first define the conversion distance from $(\n,\mc{T}^\beta_1)$ to $(\m,\mc{T}^\beta_2)$. The conversion distance from $(\n,\mc{T}^\beta_1)$ to $(\m,\mc{T}^\beta_2)$ under Gibbs-preserving superchannels (GPS) \cite{BGD26} is given by
\begin{align}
    &d_{\mathrm{GPS}}((\n,\mc{T}^\beta_1) \to (\m,\mc{T}^\beta_2)) \nonumber \\ &\coloneqq \min_{\Theta\in \Sc(A',A;B',B)}\{P[\Theta(\n),\m]: \Theta(\mc{T}^\beta_1)=\mc{T}^\beta_2\}.
\end{align}
Similarly, we define the conversion distance from $(\n,\mc{T}^\beta_1)$ to $(\m,\mc{T}^\beta_2)$ under Gibbs-preserving time-covariant superchannels (GPCS) as follows.
\begin{align}
    &d_{\mathrm{GPCS}}((\n,\mc{T}^\beta_1) \to (\m,\mc{T}^\beta_2)) \nonumber \\ &\coloneqq \min_{\Theta_c \in \mathrm{COV}(A',A;B',B)}\{P[\Theta_c(\n),\m]: \Theta_c(\mc{T}^\beta_1)=\mc{T}^\beta_2\}.
\end{align}
In both the definitions, $P[\cdot,\cdot]$ is the purified distance between two channels as defined in the preliminaries.
The conversion distances under GPS and GPCS are related as stated in the following proposition, proved in Appendix~\ref{proof:conversion_distance}. 
\begin{proposition}\label{prop:conversion_distance}
Given quantum channels $\n_{A'\to A}$ and $\m_{B'\to B}$, and their pinched counterparts, $\Theta_P^A(\n)=\n^P$ and $\Theta_P^B(\m)=\m^P$, we have the following equality
\begin{align}
    d_{\mathrm{GPCS}}&((\n,\mc{T}^\beta_1) \to (\m^P,\mc{T}^\beta_2))\nonumber\\&= d_{\mathrm{GPS}}((\n^P,\mc{T}^\beta_1)\to (\m^P,\mc{T}^\beta_2)).
\end{align}
\end{proposition}
For pinched channels $\n=\n^P$, we have $d_{\mathrm{GPCS}}((\n,\mc{T}^\beta_1) \to(\m^P,\mc{T}^\beta_2))=d_{\mathrm{GPCS}}((\n^P,\mc{T}^\beta_1) \to (\m^P,\mc{T}^\beta_2))$ implying
\begin{align}\label{eq:conversion_distance_cost}
    d_{\mathrm{GPCS}}((\n^P,&\mc{T}^\beta_1) \to (\m^P,\mc{T}^\beta_2))\nonumber \\&= d_{\mathrm{GPS}}((\n^P,\mc{T}^\beta_1)\to (\m^P,\mc{T}^\beta_2)).
\end{align}
The above equality implies that the conversion distance between two pinched channels is the same under both the classes of superchannels, GPS and GPCS.

Dynamical free energy is monotonically non-increasing under the action of GPSs and GPCSs. Therefore, the conversion distance between two channels is intrinsically related to their respective free energies. It is helpful to identify the channels with maximum resource in a set. Here we show that among pinched channels $\n^P_{A'\to A}$, the pinching channel $\mc{P}_{H_A}$ has the largest dynamical free energy.
\begin{proposition}\label{prop:alphafree}
Given a system $A$ with Hamiltonian $H_A$ whose distinct eigenvalues $\{E_k\}_k$ have degeneracies $\{d_k\}_k$, the Hypothesis testing free energy at zero error, the free energy and the sandwiched R\'{e}nyi free energy for all $\alpha\in (1,\infty)$, of the pinching channel $\mc{P}_{H_A}$ is given by
\begin{align}
    F_h^{\beta,0}[\mc{P}_{H_A}]=F^\beta&[\mc{P}_{H_A}]=F_{\alpha}^{\beta}[\mc{P}_{H_A}]\\
    &=\frac{1}{\beta}\log Z^{\beta} + \max_k\left( \frac{1}{\beta}\log d_k+ E_k\right).
\end{align}
Here $Z^{\beta}=\tr(e^{- \beta {H_A}})$ is the partition function and $\beta$ is the inverse temperature of the bath. Furthermore, $P_{H_A}$ has the highest sandwiched R\'{e}nyi free energy among all the pinched channels $\n^P_{A'\to A}$. That is, for all $\alpha\in [\frac{1}{2},1)\cup (1,\infty)$, we have
\begin{align}
    F_\alpha^{\beta}[\mc{P}_{H_A}] \ge F_\alpha^{\beta}[\n^P].
\end{align}
\end{proposition}
The detailed proof of the proposition is provided in the Appendix~\ref{proof:alphafree}. At trivial Hamiltonian, ${H_A}=c\mathbbm{1}$, the pinching channel becomes an identity channel and absolutely thermal channel is the completely depolarizing channel,
\begin{equation}
    (\mc{P}_{H_A}, \mc{T}^{\beta}) \approx (\id_{|A|}, R^\pi).
\end{equation}
Since $(\id_{|A|},R^\pi)$, where $\id_{|A|}$ is an identity operation on an ${|A|}$-dimensional space, is the standard unit of athermality in the dynamical resource theory~\cite{BGD26}, it is convenient to take the same as the standard unit to study the transformations among pinched channels as well. This choice is further supported by the fact that the identity channel has the maximum sandwiched R\'{e}nyi free energy among all channels for $\alpha \in\{1,\infty\}$~\cite{BGD26a} and from Proposition~\ref{prop:alphafree}, we have $F_h^{\beta,0}[\id_{|A|}]=F^\beta[\id_{|A|}]=F_{\alpha}^{\beta}[\id_{|A|}]=\frac{2}{\beta}\log |A|$ for all $\alpha\in (1,\infty)$ when the Hamiltonian $H_A$ is trivial.

The distillation yield from a quantum channel $(\n, \mc{T}^\beta)$ quantifies the amount of resource that can be distilled from it. The one-shot distillation yield under Gibbs-preserving time-covariant superchannels (GPCS) is defined as follows.
\begin{definition}
The one-shot distillation yield of the athermality resource $(\id_n, R^\pi)$ from $(\n,\mc{T}^\beta)$ under the set of Gibbs-preserving time-covariant superchannels (GPCS) up to an error $\varepsilon\in [0,1]$ is defined as 
    \begin{align}
        &\mathrm{CovDist}^\varepsilon(\n,\mc{T}^\beta)\nonumber \\
        &\coloneqq \sup_n \{\log n: d_{\mathrm{GPCS}}((\n,\mc{T}^\beta)\to(\id_n, R^\pi)) \le \varepsilon\}.
    \end{align}
\end{definition}
We show that the one-shot distillation yield is proportional to the $\varepsilon$-Hypothesis testing free energy in the following theorem.
\begin{theorem}\label{theorem:distill_equal}
    The one-shot athermality distillation yield from the resource $(\n^P,\mc{T}^{\beta})$, up to an error $\varepsilon \in [0,1)$ is proportional to the $\varepsilon$-hypothesis testing free energy,
    \begin{align} \label{eq:distill_equal}
          \mathrm{CovDist}^{\varepsilon}(\n^P,\mc{T}^{\beta}) = \frac{1}{2} D_h^{\varepsilon^2}[\n^P\|\mc{T}^{\beta}].
    \end{align}
\end{theorem}
\begin{proof}
    The single-shot athermality distillation of an $n$ dimensional resource $(\id_n,\mc{R}^{\pi})$ from any pinched resource $(\n^P,\mc{T}^{\beta})$ is given by
\begin{align}
    &\mathrm{CovDist}^{\varepsilon}(\n^P,\mc{T}^{\beta}) \nonumber\\
    &= \sup_n \{\log n: d_{\mathrm{GPCS}}((\n^P,\mc{T}^\beta)\to(\id_n, R^\pi)) \le \varepsilon\} \\
    &= \sup_n \{\log n: d_{\mathrm{GPS}}((\n^P,\mc{T}^\beta)\to(\id_n, R^\pi)) \le \varepsilon\} \\
    &= \frac{1}{2} D_h^{\varepsilon^2}[\n^P\|\mc{T}^{\beta}],
\end{align}
where second equality follows from Proposition~\ref{prop:conversion_distance} and we have used \cite[Theorem C1]{BGD26} for the last equality.
\end{proof}
The one-shot formation cost of the athermality resource $(\n,\mc{T}^\beta)$ is the dual quantity to the distillation yield and measures the resource needed to construct the channel using free operations. We define the formation cost under GPCSs as follows.
\begin{definition}
The one-shot formation cost of $(\n,\mc{T}^\beta)$ from $(\id_n, R^\pi)$ under the set of Gibbs-preserving time-covariant superchannels (GPCSs) up to an error $\varepsilon\in [0,1]$ is defined as
\begin{align}
    &\mathrm{CovCost}^\varepsilon( \n ,\mc{T}^\beta) \nonumber  \\
    &\coloneqq \inf_n \{\log n: d_{\mathrm{GPCS}}((\id_n, R^\pi)\to(\n,\mc{T}^\beta)) \le \varepsilon\}.
\end{align}
\end{definition}
The one-shot formation cost of $(\n^P,\mc{T}^{\beta})$ can be shown to be proportional to the smoothed max-free energy of the channel.
\begin{theorem}\label{theorem:cost_equal}
    The one-shot formation cost of a pinched athermal resource $(\n^P,\mc{T}^{\beta})$, with an error $\varepsilon \in [0,1)$, is proportional to the smoothed max-free energy of the channel,
    \begin{align} 
        \mathrm{CovCost}^{\varepsilon}(\n^P,\mc{T}^{\beta})=\frac{1}{2} D_{\max}^{\varepsilon}[\n^P\|\mc{T}^{\beta}].
    \end{align}
\end{theorem}
\begin{proof}
    The formation cost of any pinched athermal resource $(\n^P,\mc{T}^{\beta})$ from $(\id_n,\mc{R}^\pi)$ is given by
    \begin{align}
        &\mathrm{CovCost}^{\varepsilon}(\n^P,\mc{T}^{\beta}) \nonumber \\
        &=\inf_n \{\log n: d_{\mathrm{GPCS}}((\id_n, R^\pi)\to(\n^P,\mc{T}^\beta)) \le \varepsilon\}  \\
        &=\inf_n \{\log n: d_{\mathrm{GPS}}((\id_n, R^\pi)\to(\n^P,\mc{T}^\beta)) \le \varepsilon\}  \\
        &= \frac{1}{2} D_{\max}^{\varepsilon}[\n^P\|\mc{T}^{\beta}],
    \end{align}
    where the first equality follows from Eq.~\eqref{eq:conversion_distance_cost} and we have used \cite[Theorem C1]{BGD26} for the last equality. 
\end{proof}
The athermality distillation and formation tasks for a channel $\n$ are associated with the asymmetric discrimination tasks between the channel $\n$ and the absolutely thermal channel $\mc{T}^{\beta}$ \cite{BGD26}. Such a discrimination task can be carried out either by an adaptive (sequential) or a non-adaptive (parallel) strategy. Since every non-adaptive strategy is a special case of an adaptive strategy, adaptive strategies are at least as powerful as non-adaptive strategies. But, for the Stein exponent of asymmetric channel discrimination, the adaptive strategies do not have an advantage over the non-adaptive ones in the asymptotic limit~\cite{FFRS20} (see also~\cite{WW19c,WBHK20}). In the asymptotic limit, using asymmetric discrimination tasks, the athermality resource distillation yield and formation cost under GPCS are defined as follows.
\begin{definition}
    The covariant distillation yield and the formation cost in the asymptotic limit are respectively defined as
    \begin{equation}
    \mathrm{CovDist}_{\mathrm{asym}}^{\varepsilon}[\n] \coloneqq \limsup_{n \to \infty} \frac{1}{n}\mathrm{CovDist}^\varepsilon(\n^{\otimes n},\mc{T}^{\beta}{^{\otimes n}}),
    \end{equation} 
    and 
    \begin{equation}
    \mathrm{CovCost}_{\mathrm{asym}}^{\varepsilon}[\n] \coloneqq \liminf_{n \to \infty} \frac{1}{n}\mathrm{CovCost}^\varepsilon(\n^{\otimes n},\mc{T}^{\beta}{^{\otimes n}}).
    \end{equation}
\end{definition}
The following theorem states that the resource theory is reversible in the asymptotic limit, proved in Appendix~\ref{proof:asymp}.
\begin{theorem}\label{theorem:asymp}
Given an athermality resource $(\n^P,\mc{T}^\beta)$, its asymptotic distillation yield and formation cost, under Gibbs-preserving time-covariant superchannels used under parallel strategy and up to an error $\varepsilon\in(0,1)$, is given by
    \begin{equation}
        \mathrm{CovDist}_{\mathrm{asym}}^{\varepsilon}[\n^P]=\mathrm{CovCost}_{\mathrm{asym}}^{\varepsilon}[\n^P] =\frac{1}{2}D[\n^P\|\mc{T}^{\beta}].
    \end{equation}
\end{theorem}

As a result of the above theorem, in the asymptotic limit, we can achieve the conversion between two pinched channels $\n^P \to \m^P$ using Gibbs-preserving time-covariant superchannels with the optimal work cost given by
\begin{align}
    \Delta W^\beta_{\mathrm{Cov},\mathrm{ext}}&[\n^P\to\m^P]\nonumber \\
    :=&2\beta^{-1}\Big(\mathrm{CovDist}_{\mathrm{asym}}^{\varepsilon}[\n^P]-\mathrm{CovCost}_{\mathrm{asym}}^{\varepsilon}[\m^P]\Big) \\
    =&F^\beta[\n^P]-F^\beta[\m^P] \label{eq:work-cost}.
\end{align}
That is, $(\n^P,\mc{T}^\beta_1) \to (\m^P,\mc{T}^\beta_2)$ using Gibbs-preserving  time-covariant superchannels can be achieved by the optimal distillation of $(\n^P,\mc{T}^\beta_1)$ to get $(\id_n,\mc{R}^\pi)$, followed by optimal construction of $(\m^P,\mc{T}^\beta_2)$ using the $(\id_m,\mc{R}^\pi)$. If $n\ge m$, the surplus athermality can be used to extract work, and if $n\le m$, the conversion process requires a work investment. The work cost given in Equation~\eqref{eq:work-cost} is also the optimal work cost achievable under the Gibbs-preserving superchannels~\cite{BGD26}, indicating that using non time-covariant pre and postprocessing channels does not provide any advantage for conversions between pinched channels.

\section{Conclusion and future directions}\label{sec:concl}
The free energy $F^\beta[\n]$ quantifies the athermality of a quantum channel $\n$. In this work, we have shown that two channels with identical transition probabilities can have different athermality measures, depending on their ability to detect, generate, or preserve coherence between distinct energy eigenspaces. We quantified this ability by comparing $\n$, in channel relative entropy, with its pinched version $\n^P$ and with the set of all pinched channels. The resulting measures, $\mathrm{C}_2[\n]$ and $\mathrm{C}[\n]$, respectively, enter our bounds on the free energy lost when the input and output energies are measured and the outcomes discarded (Theorem~\ref{thm:channel_decompose}). For time-covariant channels, this loss is bounded above by $\beta^{-1}\mathrm{C}[\n]$. In general, two channels with the same transition probabilities between energy eigenstates can have different free energies because they process coherence differently.

Pinched channels have zero coherence-processing ability between distinct energy eigenspaces. When the input and output Hamiltonians are nondegenerate, these channels are fully described by classical transition probabilities, and Gibbs-embedding relates their athermality to classical non-uniformity. Degenerate eigenspaces can retain quantum information. Our reversibility result applies in both cases. Gibbs-preserving superchannels with time-covariant preprocessing and postprocessing (GPCSs) cannot increase $\mathrm{C}_2[\n]$ and therefore preserve the set of pinched channels. For conversions between pinched channels, GPCSs attain the same optimal accuracy as unrestricted Gibbs-preserving superchannels. With the identity channel at trivial Hamiltonian as the standard resource, the asymptotic distillation yield and formation cost per use of $\n^P$ both equal $\beta F^\beta[\n^P]/2$.

It remains open whether a coherence resource that grows sublinearly with the number of channel uses can enable asymptotically reversible conversions of general channels under GPCSs, as motivated by the corresponding question for states~\cite{Gou22}. Another meaningful direction is to provide tighter bounds on the free energy difference $F^\beta[\n]-F^\beta[\n^P]$ in terms of a more generalized notion of coherence processing ability of a channel in the energy basis. This will give deeper insights into dynamical coherence and its manipulation under thermodynamically constrained operations.

\section{Acknowledgment}
The authors thank Siddhartha Das for engaging discussions and comments on the draft. D.G.S. thanks the Department of Science and Technology (DST), Govt.~of India, for the INSPIRE fellowship. H.B. acknowledges support of the Visvesvaraya Post-Doctoral Fellowship (2025–26) in Electronics and IT from the Ministry of Electronics and Information Technology (MeitY), Govt.~of India. H.B. acknowledges funding from the National Quantum Mission, an initiative of the Department of Science and Technology, Govt of India. H.B. acknowledges support provided by the Foundation for QC Innovation (FQCI), DST-NQM T-Hub at IISc Bengaluru, in facilitating this project.

LLM usage: The authors acknowledge the use of ChatGPT Astra to assist with adapting and improving parts of proofs for Theorem~\ref{thm:channel_decompose} and Proposition~\ref{prop:alphafree}, and Figure~\ref{fig:superchannel-hamiltonian}. All the material has been independently verified by the authors, who take full responsibility for the content of this paper.

\appendix
\section*{Appendix}\label{app:app}
The detailed proofs of some results are given in this Appendix. 
\section{Proof of Theorem~\ref{thm:channel_decompose}} \label{proof:channel_decompose}
\begin{theorem*}
For a given quantum channel $\n_{A'\to A}$, its pinched version $\n^P_{A'\to A}=\Theta_P(\n)$, and the absolutely thermal channel $\mathcal{T}^\beta_{A'\to A}$, we have the following relations
\begin{align}
-\tiny{\dfrac{1}{\beta}}D_{\max}[\mc{T}^{\beta}\|\n^P] \le F^{\beta}[\n]-\beta^{-1}\mathrm{C}_2[\n] \le F^{\beta}_{\max}[\n^P],\label{eq:app:free_ene_bound_1}\\
0\le F^\beta[\n]-\beta^{-1}\mathrm{C}[\n]\le F^\beta[\mc{P}_H\circ\n]\label{eq:app:free_ene_bound_2}.
\end{align}
As a direct consequence of these relations, we have 
\begin{align}
    0\le F^\beta[\n]-F^\beta[\n^P]\le
    \min\begin{cases}
        \beta^{-1}\mathrm{C}_2[\n] + \Delta_1[\n]\\
        \beta^{-1}\mathrm{C}[\n]+ \Delta_2[\n]
    \end{cases},
\end{align}
where $\Delta_1[\n]=F_{\max}^\beta[\n^P]-F^\beta[\n^P]$ and $\Delta_2[\n]=F^\beta[\mc{P}_H\circ \n]-F^\beta[\n^P]$ are non-negative quantities.
\end{theorem*}
\begin{proof}
    We prove the upper bound of Inequality~\eqref{eq:app:free_ene_bound_1} using the following arguments. Given quantum states $\rho$, $\sigma$ and $\eta$, we note that
    \begin{align}
        D(\rho\|\sigma)-D(\rho\|\eta)=\tr\big(\rho(\log\eta-\log\sigma)\big).
    \end{align}
    The max relative entropy satisfies the relation $\eta\le e^{D_{\max}(\eta\|\sigma)}\sigma$, and for all $\supp(\rho)\subseteq \supp(\eta)$ we have 
    \begin{align}
        \tr\Big(\rho(\log\eta -\log\sigma) \Big)\le D_{\max}(\eta\| \sigma)
    \end{align}
    Substituting it back, we get
    \begin{align}\label{eq:state_bound_dmax}
        D(\rho\|\sigma)-D(\rho\|\eta)\le D_{\max}(\eta\|\sigma)
    \end{align}
    Take $\rho=\n(\psi_{RA'})$, $\sigma=\mathcal{T}^\beta(\psi_{RA'})$ and $\eta=\n^P(\psi_{RA'})$, and we get
    \begin{align}
        D(\n(\psi_{RA'})\|\mathcal{T}^\beta(\psi_{RA'}))\le &D(\n(\psi_{RA'})\|\n^P(\psi_{RA'}))\nonumber \\&+D_{\max}(\n^P(\psi_{RA'})\|\mathcal{T}^\beta(\psi_{RA'})).
    \end{align}
    Taking supremum over the input states on both sides
    \begin{align}
        D[\n\|\mathcal{T}^\beta]
        \le &\sup_{\psi_{RA'}}D(\n(\psi_{RA'})\|\n^P(\psi_{RA'}))\nonumber \\& \quad+\sup_{\phi_{RA'}} D_{\max}(\n^P(\phi_{RA'})\|\mathcal{T}^\beta(\phi_{RA'}))\\
        =&D[\n\| \n^P]+D_{\max}[\n^P\|\mathcal{T}^\beta].
    \end{align}
    The lower bound in Inequality~\eqref{eq:app:free_ene_bound_1} can be proved by taking $\rho_{RA'}=\n_{A' \to A}(\psi_{RA'}) $, $\eta_{RA'}=\mc{T}^{\beta}_{A' \to A}(\psi_{RA'}) $ and $\sigma_{RA'}= \n^P_{A' \to A}(\psi_{RA'}) $ in Inequality~\eqref{eq:state_bound_dmax}. We have
\begin{align}
    &D(\n(\psi)\|\mc{T}^\beta(\psi))-D(\n(\psi)\|\n^P(\psi)) \nonumber \\
    & \qquad \qquad \qquad \qquad \qquad\ge -D_{\max}(\mc{T}^\beta(\psi)\|\n^P(\psi)).
\end{align}
Let $\psi_0$ optimize $D[\n\|\n^P]$, that is $D[\n\|\n^P] \coloneqq D(\n(\psi_0)\|\n^P(\psi_0)$ and we know $\inf_{\psi \in \St(RA')} -D_{\max}(\mc{T}^\beta(\psi)\|\n^P(\psi))=-D_{\max}[\mc{T}^{\beta}\|\n^P]$, then
\begin{align}
    D[\n\|\mc{T}^{\beta}]-D[\n\|\n^P] \ge -D_{\max}[\mc{T}^{\beta}\|\n^P].
\end{align}
Thus,we have the first inequality and for proving the second inequality, from Eq.~\eqref{eq:pinching-decom}, we have $D(\rho\|\mc{P}_H(\sigma)) \ge D(\rho\|\mc{P}_H(\rho))$. Let $\rho=\n_{A' \to A}(\psi_{RA'})$ and $\sigma=\m_{A' \to A} \circ \mc{P}_H(\psi_{RA'})$, we have
\begin{align}
    D(\n(\psi)\|\m^P(\psi)) \ge D(\n(\psi)\|\mc{P}_H \circ \n(\psi))
\end{align}
Using this expression and state decomposition relation~\eqref{eq:state-decom}, we have
\begin{align}
    D(\n(\psi)\|\mc{T}^{\beta}(\psi)) &\le D(\n(\psi)\|\m^P(\psi))\nonumber \\
    &\quad + D(\mc{P}_H \circ \n (\psi)\|\mc{T}^{\beta}(\psi)).
\end{align}
Taking supremum over the states on both sides of the equation, we have
\begin{align}
    D[\n\|\mc{T}^{\beta}] \le D[\n\|\m^P]+D[\mc{P}_H \circ \n \|\mc{T}^{\beta}].
\end{align}
Since the inequality is true for any $\m$, we get
\begin{align}
     D[\n\|\mc{T}^{\beta}] \le \inf_{\m^P} D[\n\|\m^P]+D[\mc{P}_H \circ \n \|\mc{T}^{\beta}].
\end{align}
The lower bound of Inequality~\eqref{eq:app:free_ene_bound_2} is proved by observing that $D[\n\|\mc{T}^\beta] \ge \inf_{\m \in \Ch(A',A)} D[\n\|\Theta_P(\m)]$ since $\mc{T}^\beta$ is a pinched channel.
\end{proof}
\section{Gibbs-embedding Channels} \label{app:gibbs-embed}
The resource theory of athermality of quasi-classical states (states $\rho$ such that $[\rho,H]=0$) with thermal operation considered free, is equivalent to the classical resource theory of non-uniformity~\cite{GMN+15,Gou22}. Assuming that the Gibbs state has rational eigenvalues, this equivalence can be shown using the Gibbs-embedding map as follows. For a Hamiltonian $H=\sum_{i=1}^{n_E} E_i\Pi_{E_i}$ where $\Pi_{E_i}$ projects onto the eigenspace $\mathcal H_i$ of dimension $e_i$. The thermal state is $\gamma^\beta=\sum_i g_i\Pi_{E_i}$, where $g_i=e^{-\beta E_i}/Z^\beta$ and $Z^\beta=\sum_i e_i e^{-\beta E_i}$. For the exact finite-dimensional embedding, assume that all $g_i$ are rational, i.e., $g_i=d_i/D$ with positive integers $d_i$, so that
$D=\sum_i e_i d_i$. The Gibbs-embedding channel $\mathcal G:A\to X$,
with output space $\mathcal H_X=\bigoplus_i(\mathcal H_i\otimes
\mathbb C^{d_i})$, is given by~\cite{BHN+15,CTK18,RT22}
\begin{align}
    \mathcal G(\rho)=\bigoplus_{i=1}^{n_E} \bigl[(\Pi_{E_i}\rho\Pi_{E_i})\otimes\pi_{d_i}\bigr],
\end{align}
where $\pi_{d_i}$ is the maximally mixed state of dimension $d_i$. Assuming that the output Hamiltonian is trivial, $\mc{G}$ is a Gibbs-preserving channel i.e. $\mathcal{G}(\gamma^\beta)=\pi_D$. Any quasi-classical state $\bar{\rho}$ and $\gamma^\beta$ are simultaneously diagonalizable in an energy-eigenbasis, therefore $\mc{G}$ preserves the quasi-classical nature of states. In particular, when the input Hamiltonian is nondegenerate, $\mc{G}$ can be seen as a stochastic map between two probability distributions. We also define an associated map $\mathcal{G}^*$ on $\mathbb{C}^D$ by noting that the image of $\mathcal{G}$ is on the Hilbert space $\oplus_i \mathbb{C}^{e_i}\otimes\mathbb{C}^{d_i}$ where $e_i$ is the degeneracy of the $i$-th energy level. Let $\Pi_i$ be the projection onto the $i$-th block. The map $\mathcal{G}^*$ is given by
\begin{align}\label{eq:inverse-gibbs-embed}
    \mathcal{G}^*(\sigma):=\bigoplus_i^{n_E}\tr_{d_i}(\Pi_i\sigma\Pi_i).
\end{align}
where $\tr_{d_i}$ is the $d_i$ dimensional partial trace on the second system. As a result, $\mathcal{G}^*(\sigma)$ is a state in $\oplus_i\mathbb{C}^{e_i}$, and in particular $\mathcal{G}^*(\pi_D)=\gamma^{\beta}$. For a general state $\sigma$, we see that $\mathcal{G}^*\circ\mathcal{G}(\sigma)=\mathcal{P}_H(\sigma)$ and therefore, in the space of quasi-classical states $\bar{\rho}$, the channel $\mathcal{G}^*$ is the left inverse of $\mathcal{G}$, i.e. $\mathcal{G}^*\circ\mathcal{G}(\bar{\rho})=\bar{\rho}$. For the sake of brevity, we call $\mathcal{G}^*$ the associated inverse of the Gibbs-embedding channel $\mc{G}$.

For each quasi-classical state $\bar{\rho}$, choose an energy eigenbasis that diagonalizes $\bar{\rho}$ within each eigenspace. This basis also diagonalizes $\gamma^\beta$ and can depend on $\bar{\rho}$ when $H$ is degenerate. Let $p_{i,a}$, $1\leq a\leq e_i$, be the eigenvalues of the $i$th block of $\bar{\rho}$. The eigenvalue vector $q$ of $\mathcal G(\bar{\rho})$ contains $d_i$ copies of $p_{i,a}/d_i$ for each $(i,a)$. Applying the data-processing inequality to $\mathcal G$ and $\mathcal G^*$ gives~\cite{LJR15,BJH22}
\begin{align}
    D(\bar{\rho}\|\gamma^\beta)
    =D(\mathcal G(\bar{\rho})\|\pi_D)
    =D(q\|u_D),
\end{align}
where $u_D$ is the uniform distribution on $D$ outcomes.

Since $\mathcal G^*$ recovers both $\bar{\rho}$ and $\gamma^\beta$, the pair $(\bar{\rho},\gamma^\beta)$ is freely interconvertible with $(q,u_D)$ under Gibbs-preserving channels. For irrational Gibbs weights, the finite embedding applies to arbitrarily close rational approximations of the Gibbs state. For arbitrary Gibbs weights, thermo-majorization characterizes conversions between quasi-classical states under both Gibbs-preserving channels and closed thermal operations~\cite{JWZ+00,Gou22}.

\section{Proof of Lemma~\ref{lem:gibbs-embed}} \label{proof:gibbs-embed}

\begin{lemma*}
The Gibbs-embedding channel $\mathcal{G}_{A\to X}$ and its associated inverse $\mathcal{G}^*_{X\to A}$ are pinched channels in energy basis,
\begin{align}
    \mc{P}_{H_X}\circ \mc{G}_{A\to X}&=\mc{G}_{A\to X}\circ \mc{P}_{H_{A}}=\mc{G}_{A\to X}\\
    \text{and }~~ 
    \mc{P}_{H_{A}}\circ \mc{G}^*_{X\to A}&=\mc{G}^*_{X\to A}\circ \mc{P}_{H_{X}}=\mc{G}^*_{X\to A}.
\end{align}
Here, we have assumed that the output Hamiltonian of the Gibbs-embedding channel is trivial.
\end{lemma*}

\begin{proof}
Let the Hamiltonian of the input system $A$ be given by $H_A=\sum_i E_i \Pi_{E_i}$, and by construction, the Hamiltonian of the system $X$ is trivial, $H_X=\mathbbm{1}$. The corresponding pinching channels are given by $\mathcal{P}_{H_A}(\rho)= \sum_i \Pi_{E_i}\rho\Pi_{E_i}$ $\forall~\rho\in\St(A)$, and $\mathcal{P}_{H_{X}}(\sigma)=\sigma$ $\forall~\sigma\in\St(X)$. Therefore, the action of the pinching superchannel on the Gibbs-embedding channel $\Theta_P(\mathcal{G}_{A\to X})$ is given by 
\begin{align}
    \mc{P}_{H_X}\circ \mc{G} \circ \mc{P}_{H_A}(\rho)&=\mc{G} \circ \mc{P}_{H_A}(\rho)\\
&= \oplus_k^n \Pi_{E_k} \left( \sum_i \Pi_{E_i}\rho \Pi_{E_i}\right) \Pi_{E_k}\otimes\pi_{d_k}\\
    &= \oplus_k^n \Pi_{E_k} \rho \Pi_{E_k}\otimes\pi_{d_k}=\mathcal{G}(\rho).
\end{align}
The last step is due to the orthogonality of the energy eigenspaces. On the other hand $\mc{P}_{H_A} \circ \mc{G}^* \circ \mc{P}_{H_X}=\mc{P}_{H_A} \circ \mc{G}^*$, and since the output of $\mathcal{G}^*$ is block diagonal in energy basis, we have $\mathcal{P}_{H_A}\circ \mathcal{G}^*=\mathcal{G}^*$. 
\end{proof}
\section{Superchannels keeping set of pinched channels invariant}\label{app:pin_pin}
The following lemma shows that the largest class of superchannels $\Theta \in \Sc(A',A;B',B)$ that map pinched channels to pinched channels are those satisfying $ \Theta_P^B \circ \Theta \circ \Theta_P^A=\Theta \circ \Theta_P^A$.
\begin{lemma}\label{lem:larget_sc_pin_pin}
    The superchannels $\Theta \in \Sc(A',A;B',B)$ map pinched channels $\n^P\in \Ch(A',A)$ to pinched channels $\m^P\in \Ch(B',B)$, that is,
    \begin{equation}\label{eq:pin_pin}
        \Theta(\n^P)=\m^P,
    \end{equation} if and only if
    \begin{align}
        \Theta_P^B \circ \Theta \circ \Theta_P^A=\Theta \circ \Theta_P^A.
    \end{align}
\end{lemma}
\begin{proof}
    The action of pinching superchannel on both sides of Eq.~\eqref{eq:pin_pin} gives us
    \begin{align}
        \Theta_P^B \circ \Theta \circ \Theta_P^A(\n)=\Theta_P^B (\m),
    \end{align}
    where $\Theta_P^A(\n)=\n^P$ and $\Theta_P^B (\m)=\m^P$. From the above equation and Eq.~\eqref{eq:pin_pin}, for all channels $\n$, we have $\Theta_P^B \circ \Theta \circ \Theta_P^A(\n)=\Theta \circ \Theta_P^A(\n)$.
    
    To prove the opposite implication, we assume $\Theta_P^B \circ \Theta \circ \Theta_P^A=\Theta \circ \Theta_P^A$. Therefore
    \begin{align}
        \Theta \circ \Theta_P^A (\n)=\Theta_P^B \circ \Theta \circ \Theta_P^A (\n) =\m^P,
    \end{align}
    where $\m=\Theta \circ \Theta_P^A (\n)$ for all $\n \in \Ch(A',A)$.

Thus, we have proved that $\Theta(\n^P)=\m^P \iff \Theta_P^B \circ \Theta \circ \Theta_P^A(\n)=\Theta \circ \Theta_P^A(\n)$ for all channels $\n \in \Ch(A',A)$.
\end{proof}
\section{Proof of Proposition~\ref{prop:conversion_distance}}\label{proof:conversion_distance}
\begin{proposition*}
Given quantum channels $\n_{A'\to A}$ and $\m_{B'\to B}$, and their pinched counterparts, $\Theta_P^A(\n)=\n^P$ and $\Theta_P^B(\m)=\m^P$, we have the following equality
\begin{align}
    d_{\mathrm{GPCS}}&((\n,\mc{T}^\beta_1) \to (\m^P,\mc{T}^\beta_2))\nonumber\\&= d_{\mathrm{GPS}}((\n^P,\mc{T}^\beta_1)\to (\m^P,\mc{T}^\beta_2)).
\end{align}
\end{proposition*}
\begin{proof}
The following is a useful lemma, stating the monotonicity of channel purified distance under the action of any superchannel, used in proving the proposition.
    \begin{lemma}\label{lemma:purified_monotone}
        Given two quantum channels $\n_{A' \to A}$ and $\m_{A' \to A}$, the purified distance $P[\n, \m]$ between them is monotonically non-increasing under the action of any superchannel $\Theta \in \Sc(A',A; B',B)$, i.e.
        \begin{equation}
            P[\n,\m] \ge P[\Theta(\n),\Theta(\m)].
        \end{equation}
    \end{lemma}
    \begin{proof}
        Let the realization of any superchannel $\Theta \in \Sc(A',A,B',B)$ be $\Theta(\n)=\mc{Q}^{\mathrm {post}}\circ(\id_{R'}\otimes \n) \circ\mc{Q}^{\mathrm {pre}}$. Due to the monotonicity of purified distance between states under the channel $\id_R\otimes \mc{Q}^{\mathrm{post}}$, we have 
        \begin{align}
            &P[\Theta(\n), \Theta(\m)]\nonumber \\ 
            &= \sup_{\psi\in\St(B'R)}P(\id_{R}\otimes \Theta(\n)(\psi), \id_R\otimes\Theta(\m)(\psi))\\
            &\le \sup_{\psi_{B'R}} P(\id_{RR'}\otimes(\n\circ \mc{Q}^{\mathrm{pre}})(\psi),  \id_{RR'}\otimes(\m\circ \mc{Q}^{\mathrm{pre}})(\psi))  \\
            &=\sup_{\substack{\rho\in\St(A'R'R),\\
            \rho=(\id_R\otimes \mc{Q}^{\mathrm{pre}})(\psi_{B'R})}} P(\id_{RR'}\otimes\n(\rho),  \id_{RR'}\otimes\m(\rho))\\
            &\le P[\n, \m].
        \end{align}
        We have used the relation $\id_{R}\otimes((\id_{R'}\otimes\n)\circ \mc{Q}^{\mathrm {pre}})=\id_{RR'}\otimes(\n\circ \Q^{\mathrm {pre}})$.
    \end{proof}
For proving the proposition, we will first show that $\mathrm{l.h.s.}\ge\mathrm{r.h.s.}$
\begin{align}
    &d_{{\mathrm{GPCS}}}((\n,\mc{T}^\beta_1)\to(\m^P,\mc{T}^\beta_2)) \nonumber\\
    &= \min_{\Theta_c \in \mathrm{COV}(A',A;B',B)}\{P[\Theta_c(\n),\m^P]: \Theta_c(\mc{T}^\beta_1)=\mc{T}^\beta_2\} \\
    & \geq \min_{\Theta_c \in \mathrm{COV}(A',A;B',B)}\{P[\Theta_P^B \circ \Theta_c(\n),\m^P]: \Theta_c(\mc{T}_1^\beta)=\mc{T}_2^\beta\} \\
    &= \min_{\Theta_c \in \mathrm{COV}(A',A;B',B)}\{P[\Theta_c \circ \Theta_P^A(\n),\m^P]: \Theta_c(\mc{T}_1^\beta)=\mc{T}_2^\beta\}\label{eq:covar} \\
    & \geq \min_{\Theta \in \mathrm{SC}(A',A;B',B)}\{P[\Theta(\n^P),\m^P]: \Theta(\mc{T}_1^\beta)=\mc{T}_2^\beta\}  \\
    &= d_{\mathrm{GPS}}((\n^P,\mc{T}_1^\beta) \to (\m^P,\mc{T}_2^\beta).
\end{align}
We have used the relation $\Theta^B_P(\m^P)=\m^P$, and the monotonicity of channel purified distance under superchannel $\Theta_P$ to show the first inequality. The equality in Eq.~\eqref{eq:covar} follows from Eq.~\eqref{eq:cov_commut_pinch}. To show $\mathrm{l.h.s.}\le\mathrm{r.h.s.}$, we again use monotonicity of channel purified distance,
\begin{align}
    &d_{\mathrm{GPS}}((\n^P,\mc{T}_1^\beta) \to (\m^P,\mc{T}_2^\beta)\nonumber\\
    &= \min_{\Theta \in \mathrm{SC}(A',A;B',B)}\{P[\Theta \circ \Theta_P^A(\n),\m^P]: \Theta(\mc{T}_1^\beta)=\mc{T}_2^\beta\} \\
    & \geq \min_{\Theta \in \mathrm{SC}(A',A;B',B)}\{P[\Theta_P^B \circ \Theta \circ \Theta_P^A(\n),\m^P]: \Theta(\mc{T}_1^\beta)=\mc{T}_2^\beta\} \\
    &= \min_{\Theta'=\Theta_P^B \circ \Theta \circ \Theta_P^A
}\{P[\Theta'(\n),\m^P]: \Theta(\mc{T}_1^\beta)=\mc{T}_2^\beta\} \\
    & \geq \min_{\Theta_c \in \mathrm{COV}(A',A;B',B)}\{P[\Theta_c(\n),\m^P]: \Theta_c(\mc{T}_1^\beta)=\mc{T}_2^\beta\} \\
    &= d_{\mathrm{GPCS}}((\n,\mc{T}_1^\beta)\to(\m^P,\mc{T}_2^\beta)),
\end{align}
The final inequality follows since $ \Theta_P^B \circ \Theta \circ \Theta_P^A  \in \mathrm{COV}(A',A;B',B)$ for any channel $\Theta\in \Sc(A',A;B',B)$. In fact, the pre and postprocessing of such a superchannel can be shown to be pinched channels.
\end{proof}
\section{Proof of Proposition~\ref{prop:alphafree}} \label{proof:alphafree}
\begin{proposition*}
Given a system $A$ with Hamiltonian $H_A$ whose distinct eigenvalues $\{E_k\}_k$ have degeneracies $\{d_k\}_k$, the Hypothesis testing free energy at zero error, the free energy and the sandwiched R\'{e}nyi free energy for all $\alpha\in (1,\infty)$, of the pinching channel $\mc{P}_{H_A}$ is given by
\begin{align}
    F_h^{\beta,0}[\mc{P}_{H_A}]=F^\beta&[\mc{P}_{H_A}]=F_{\alpha}^{\beta}[\mc{P}_{H_A}]\\
    &=\frac{1}{\beta}\log Z^{\beta} + \max_k\left( \frac{1}{\beta}\log d_k+ E_k\right).
\end{align}
Here $Z^{\beta}=\tr(e^{- \beta {H_A}})$ is the partition function and $\beta$ is the inverse temperature of the bath. Furthermore, $P_{H_A}$ has the highest sandwiched R\'{e}nyi free energy among all the pinched channels $\n^P_{A'\to A}$. That is, for all $\alpha\in [\frac{1}{2},1)\cup (1,\infty)$, we have
\begin{align}
    F_\alpha^{\beta}[\mc{P}_{H_A}] \ge F_\alpha^{\beta}[\n^P].
\end{align}
\end{proposition*}
\begin{proof}
    The sandwiched R\'enyi free energy of a channel $\n_{A' \to A}$ is defined through corresponding channel divergences as
    \begin{equation}
        F_{\alpha}^{\beta}[\mc{P}_{H_A}]= \frac{1}{\beta}D_{\alpha}[\mc{P}_{H_A}\|\mc{T}^{\beta}].
    \end{equation}
    for all $\alpha\in [\frac{1}{2},1)\cup (1,\infty)$.
    
Let the maximally entangled state be defined relative to the eigen basis of the Hamiltonian. Then the Choi states of the channels are $\Phi^{\mc{P}_{H_A}}=\frac{1}{|R|}(\sum_{i,j}\ket{i}\bra{j} \otimes \sum_k \Pi_{E_k} \ket{i}\bra{j} \Pi_{E_k})$ and $\Phi^{\mc{T}^{\beta}}=\frac{\mathbbm{1}}{|R|} \otimes \gamma^{\beta}_A$. Thus,
\begin{align}
        D&_{\max}[\mc{P}_{H_A}\|\mc{T}^{\beta}]\\
        &= D_{\max}(\Phi^{\mc{P}_{H_A}}\|\Phi^{\mc{T}^{\beta}})\\
        &=\log \mu_{\max}\left( \left(\frac{\mathbbm{1}}{|R|} \otimes \gamma^{\beta}_A\right)^{-\frac{1}{2}} \right.\nonumber  \\
        &\qquad \left( \sum_{i,j}\ket{i}\bra{j} \otimes \sum_k \Pi_{E_k} \ket{i}\bra{j} \Pi_{E_k}\right) \left. \left(\frac{\mathbbm{1}}{|R|} \otimes \gamma^{\beta}_A\right)^{-\frac{1}{2}}\right)\\
        & =\log \mu_{\max}\Bigg( Z^{\beta}\left(\mathbbm{1} \otimes e^{\frac{1}{2}\beta {H_A}}\right) \Bigg. \nonumber \\
        &\qquad \Bigg(\sum_{i,j}\ket{i}\bra{j} \otimes \sum_k \Pi_{E_k} \ket{i}\bra{j} \Pi_{E_k}\Bigg) \Bigg. \left( \mathbbm{1} \otimes e^{\frac{1}{2}\beta {H_A}} \right) \Bigg)\\
        &=\log Z^{\beta} +\log \mu_{\max}\left(\sum_{i,j,k}\ket{i}\bra{j} \otimes e^{\beta E_k}\Pi_{E_k} \ket{i}\bra{j} \Pi_{E_k}\right),
        \end{align}
      where we have used the definition of max-relative entropy of states, $\mu_{\max}(\Lambda)$ represents the maximum eigenvalue of the operator $\Lambda$. Since the basis $\{\ket{i},\ket{j}\}$ are energy eigen vectors,
    \begin{align}
             D_{\max}[\mc{P}_{H_A}\|\mc{T}^{\beta}]&= \log Z^{\beta} +\log \max_k(d_k e^{\beta E_k})\\
             &= \log Z^{\beta} + \max_k( \log d_k+ \beta E_k).\label{eq:dmax-ph}
        \end{align}
To find the Hypothesis testing relative entropy of the channels, let $\max_k( \log d_k+ \beta E_k) \coloneqq \log \tilde{d}+ \beta \tilde{E}$. The actions of the pinching channel and the absolutely thermal channel on a state, maximally entangled over the energy eigenspace of $\tilde{E}$, $\ket{\Phi} \coloneqq \frac{1}{\sqrt{\tilde{d}}} \sum_i \ket{\tilde{E}_i} \ket{\tilde{E}_i}$, are given by,
\begin{align}
    \id_R \otimes \mc{P}_{H_A}&(\op{\Phi}) \nonumber\\
    &= \frac{1}{\tilde{d}} \sum_{i,j} \ket{\tilde{E}_i}\bra{\tilde{E}_j} \otimes \sum_k \Pi_k \ket{\tilde{E}_i}\bra{\tilde{E}_j}\Pi_k\\
    &=\frac{1}{\tilde{d}} \sum_{i,j} \ket{\tilde{E}_i}\bra{\tilde{E}_j} \otimes \ket{\tilde{E}_i}\bra{\tilde{E}_j}\\
    &= \op{\Phi}\label{eq:app:1},
\end{align}
where $\sum_k \Pi_{E_k} \ket{\tilde{E}_i}\bra{\tilde{E}_j}\Pi_{E_k}=\sum_k \delta_{ik} \delta_{jk}\ket{\tilde{E}_i}\bra{\tilde{E}_j}$ and
\begin{align}
    \id_R \otimes \mc{T}^{\beta}(\op{\Phi})&= \frac{1}{\tilde{d}} \sum_{i,j} \ket{\tilde{E}_i}\bra{\tilde{E}_j} \otimes \delta_{ij}\gamma^{\beta}\\
    &=  \frac{1}{\tilde{d}} \sum_i\ket{\tilde{E}_i}\bra{\tilde{E}_i} \otimes \gamma^{\beta} \label{eq:app:2}.
\end{align}
Note that the projector onto the state $\id_R \otimes \mc{P}_{H_A}(\op{\Phi})$ is the same state.
Therefore,
\begin{align}
    &D_h^0[\mc{P}_{H_A}\|\mc{T}^{\beta}] \nonumber \\
    &= \sup_{\op{\psi} \in \St(RA')} D_h^0(\id_R \otimes\mc{P}_{H_A}(\op{\psi})\|\id_R \otimes\mc{T}^{\beta}(\op{\psi}))\\
    & \ge  D_h^0(\id_R \otimes\mc{P}_{H_A}(\op{\Phi})\|\id_R \otimes\mc{T}^{\beta}(\op{\Phi}))\\
    &=-\log\tr(\op{\Phi}  \mc{T}^{\beta}_{A' \to A}(\op{\Phi}_{RA'})),
\end{align}
where the definition $D_h^0(\rho\|\sigma)=-\log \tr(\Pi_{\rho}\sigma)$ is used with $\Pi_{\rho}$ being the projector onto the state $\rho$.
Substituting Eqs.~\eqref{eq:app:1} and~\eqref{eq:app:2} in the above inequality, we have
\begin{align}
     &D_h^0[\mc{P}_{H_A}\|\mc{T}^{\beta}] \nonumber \\
     & \ge  -\log\tr\left( \frac{1}{\tilde{d}^2} \sum_{i,j} \tr(\ket{\tilde{E}_i}\bra{\tilde{E}_j}) \otimes \bra{\tilde{E}_j}\gamma^{\beta}\ket{\tilde{E}_i} \right) \\
     & = -\log \left( \frac{1}{\tilde{d}^2} \frac{\tilde{d} e^{-\beta \tilde{E}}}{Z^{\beta}}\right)\\
     &= \log Z^{\beta} + \log \tilde{d}+ \beta \tilde{E}. \label{eq:DH_pinching_ge}
\end{align}
The $\varepsilon_1$-Hypothesis testing relative entropy and smoothed max-free energy with an error $\varepsilon_2$, for any channels $\n$ and $\m$, are related by the following expression~\cite{WW19c}
\begin{align}
 D_h^{\varepsilon_1}[\n\|\m] \le D_{\max}^{\varepsilon_2}[\n\|\m]+\log\Big(\frac{1}{1-\varepsilon_1-\varepsilon_2}\Big).
\end{align}
Taking $\varepsilon_1=0=\varepsilon_2$, we have $D_h^0[\n\|\m] \le D_{\max}[\n\|\m]$. Using this and Eqs.~\eqref{eq:dmax-ph} and~\eqref{eq:DH_pinching_ge}, we have
\begin{equation}\label{eq:pinching_hyp_free}
     D_h^0[\mc{P}_{H_A}\|\mc{T}^{\beta}]=\log Z^{\beta} + \max_k( \log d_k+ \beta E_k).
\end{equation}
For arbitrary channels $\n$ and $\m$, due to monotonicity of Petz R\'enyi divergence $\overline{D}_\alpha[\n\|\m]$ and sandwiched R\'enyi divergence $D_\alpha[\n\|\m]$ in $\alpha$ and since $\lim_{\alpha \to 1}D_\alpha[\n\|\m]=\lim_{\alpha \to 1}\overline{D}_\alpha[\n\|\m]=D[\n\|\m]$~\cite[Lemma 10]{CMW16}, we have $D_h^0[\n\|\m]=\overline{D}_0[\n\|\m] \le D[\n\|\m] \le D_{\max}[\n\|\m]$. From these arguments and since $D_h^0[\mc{P}_{H_A}\|\mc{T}^\beta]=D_{\max}[\mc{P}_{H_A}\|\mc{T}^\beta]$~(Eqs.~\eqref{eq:dmax-ph} and~\eqref{eq:pinching_hyp_free}), we have
\begin{equation}
    D_{\alpha}[\mc{P}_{H_A}\|\mc{T}^{\beta}]=\log Z^{\beta} + \max_k( \log d_k+ \beta E_k)
\end{equation}
for all $\alpha\in (1,\infty)$ along with $D_h^0[\mc{P}_{H_A}\|\mc{T}^{\beta}]=D[\mc{P}_{H_A}\|\mc{T}^{\beta}]=\log Z^{\beta} + \max_k( \log d_k+ \beta E_k)$.

The second part of the theorem can be proved as follows. Define a Gibbs-preserving time-covariant superchannel $\Theta_{\n^P}(\m)=\m\circ \n^P$. Due to monotonicity of sandwiched R\'enyi free energy, we have
\begin{align}
        F_\alpha^{\beta}[\mc{P}_{H_A}] &\ge F_\alpha^{\beta}[\Theta_{\n^P}(\mc{P}_{H_A})]  \\
        &= F_\alpha^{\beta}[\n^P],
    \end{align}
for all $\alpha\in [\frac{1}{2},1)\cup (1,\infty)$.
\end{proof}
\section{Proof of Theorem~\ref{theorem:asymp}}\label{proof:asymp}
\begin{theorem*}
Given an athermality resource $(\n^P,\mc{T}^\beta)$, its asymptotic distillation yield and formation cost, under Gibbs-preserving time-covariant superchannels used under parallel strategy and up to an error $\varepsilon\in(0,1)$, is given by
\begin{align}
    \mathrm{CovDist}_{\mathrm{asym}}^{\varepsilon}[\n^P]&=\mathrm{CovCost}_{\mathrm{asym}}^{\varepsilon}[\n^P] \\
    &=\frac{1}{2}D[\n^P\|\mc{T}^{\beta}].
\end{align}
\end{theorem*}
\begin{proof}
In the asymptotic limit, using Theorem~\ref{theorem:distill_equal} and from~\cite[Theorem 1]{CMW16} we have,
\begin{align}
    \mathrm{CovDist}^{\varepsilon}_{\mathrm{asym}}&[\n^P]\nonumber \\
    &= \limsup_{n \to \infty}\frac{1}{n}\mathrm{CovDist}^{\varepsilon}((\n^P)^{\otimes n},(\mc{T}^{\beta}) ^{\otimes n}) \\
    &= \limsup_{n \to \infty}\frac{1}{n}  \left(\frac{1}{2} D_h^{\varepsilon^2}[(\n^P)^{\otimes n}\|(\mc{T}^{\beta})^{\otimes n}]\right)\\
    &= \frac{1}{2} D[\n^P\|\mc{T}^\beta],\label{distill_asym}
\end{align}
where $\varepsilon^2 \in (0,1)$.

Similarly, in the asymptotic limit, using Theorem~\ref{theorem:cost_equal} and asymptotic equipartition property under $n$ uses of channels in non-adaptive strategy~\cite[Theorem 4.1]{FGR26}, we have, for an error $\varepsilon \in (0,1)$,
    \begin{align}
         \mathrm{CovCost}_{\mathrm{asym}}^{\varepsilon}&[\n^P]\nonumber \\
         &= \liminf_{n \to \infty}\frac{1}{n}\mathrm{CovCost}^{\varepsilon}((\n^P)^{\otimes n},(\mc{T}^{\beta}) ^{\otimes n})\\
        &=\liminf_{n \to \infty}\frac{1}{n} \left(\frac{1}{2}D_{\max}^{\varepsilon}[(\n^P)^{\otimes n}\|(\mc{T}^{\beta})^{\otimes n}] \right) \\
        &= \frac{1}{2} D[\n^P\|\mc{T}^{\beta}].\label{cost_asym}
    \end{align}
    Using Eqs.~\eqref{distill_asym} and~\eqref{cost_asym}, we have
    \begin{equation}
        \mathrm{CovDist}_{\mathrm{asym}}^{\varepsilon}[\n^P]=\frac{1}{2}D[\n^P\|\mc{T}^\beta]=\mathrm{CovCost}_{\mathrm{asym}}^{\varepsilon}[\n^P].
    \end{equation}
\end{proof}
\bibliography{bib}
\end{document}